\documentclass[12pt]{article}
\usepackage{amscd, amsmath}
\usepackage{amsthm, amssymb, mathrsfs}
\usepackage{mathtools}
\usepackage{sectsty}
\usepackage{slashed}
\usepackage{scalerel}
\usepackage[bottom,flushmargin]{footmisc}
\usepackage{mathrsfs}
\usepackage{float}
\usepackage{array}
\usepackage{accents}
\usepackage{empheq}
\usepackage[dvipsnames]{xcolor}
\usepackage[most]{tcolorbox}
\usepackage[british]{babel}
\usepackage{tikz-cd} 
\usepackage{hyperref}
\usepackage{tocloft}
\usepackage{titlesec}
\usepackage{cite} 
\usepackage{lmodern}
\usepackage{setspace}
\usepackage{enumitem}
\usepackage{appendix}
\usepackage{doi}
\usepackage{slashed}

\titlelabel{\thetitle.\quad}
\titleformat*{\section}{\fontsize{16}{19}\bfseries\selectfont}
\titleformat*{\subsection}{\fontsize{13}{17}\bfseries\selectfont}
\subsubsectionfont{\normalfont\itshape}

\renewcommand{\baselinestretch}{1.2}
\newcommand{\linebr}{\\[0.2em]}

\definecolor{myblue1}{RGB}{0, 0, 139}
\hypersetup{
    linktocpage,
    colorlinks,
    citecolor=myblue1,
    filecolor=black,
    linkcolor=myblue1,
    urlcolor=myblue1
}

\newtheorem{theorem}{Theorem}[section]
\newtheorem{lemma}[theorem]{Lemma}
\newtheorem{proposition}[theorem]{Proposition}
\newtheorem{corollary}[theorem]{Corollary}
\theoremstyle{remark}
\newtheorem{remark}[theorem]{{\bf Remark}}

\numberwithin{equation}{section}

\newcommand{\SU}{\mathrm{SU}}
\newcommand{\su}{\mathfrak{su}}
\newcommand{\U}{\mathrm{U}}

\newcommand{\uu}{\mathfrak{u}}
\newcommand{\mm}{\mathfrak{m}}

\newcommand{\CC}{\mathbb{C}}
\newcommand{\RRR}{\mathbb{R}}
\newcommand{\ZZ}{\mathbb{Z}}
\newcommand{\dd}{{\mathrm d}}
\newcommand{\vol}{\mathrm{vol}}
\newcommand{\Vol}{\mathrm{Vol}}
\newcommand{\diag}{\mathrm{diag}}
\newcommand{\Sym}{{\rm Sym}}
\newcommand{\ad}{\mathrm{ad}}
\newcommand{\Ad}{\mathrm{Ad}}
\newcommand{\Tr}{\mathrm{Tr}}
\newcommand{\tr}{\mathrm{tr}}

\newcommand{\Iso}{\mathrm{Iso}}
\newcommand{\beq}{\begin{equation}}
\newcommand{\eeq}{\end{equation}}
\newcommand{\bal}{\begin{align}}
\newcommand{\eal}{\end{align}}
\newcommand{\LL}{{\text{\scalebox{.9}{$L$}}}}

\newcommand{\PPP}{{\text{\scalebox{.8}{$P$}}}}
\newcommand{\MMM}{{\text{\scalebox{.8}{$M$}}}}
\newcommand{\KKK}{{\text{\scalebox{.8}{$K$}}}}

\newcommand{\Ric}{\mathrm{Ric}}

\newcommand{\GSM}{G_{\mathrm{SM}}}
\newcommand{\ML}{\mathcal{M}_L}

\makeatletter
\def\blfootnote{\xdef\@thefnmark{}\@footnotetext}
\makeatother

\begin{document}

\begin{titlepage}

\title{{\bf Kaluza-Klein vacua with $(\SU(3) \times \SU(2) \times \U(1))/\ZZ_6$ isometries}}

\author{João Baptista}
\date{\vspace{-.3cm}December 2026}

\maketitle

\thispagestyle{empty}
\vskip 10pt
{\centerline{{\large \bf{Abstract}}}}
\noindent
In Kaluza-Klein models with internal space $K = \SU(3)$, the bi-invariant metric is unstable along a deformation that breaks its isometry group to $\GSM = (\SU(3) \times \SU(2) \times \U(1))/\ZZ_6$. With the Einstein-Hilbert action alone, however, that deformation runs away and no vacua with $\GSM$ isometries exist. So we introduce a 3-form and a 5-form field strength in the higher-dimensional theory, whose internal fluxes generate the real cohomology ring of $\SU(3)$. We show that the field equations then admit an explicit two-parameter family of product vacua whose internal metrics have $\GSM$ as the connected isometry group. The field equations imply that the internal metric is Einstein for a connection with totally skew torsion, and that the 4D Einstein constant is smaller than the internal one. On metrics with $\GSM$ isometries, the vacuum equations become three explicit algebraic equations, which we solve in closed form. 
The solutions are parameterized by the points of a fixed algebraic curve. Each point of the curve, together with an overall size, determines the internal metric, the fluxes, the 4D Einstein constant, and the higher-dimensional cosmological constant. This family of solutions contains anti-de Sitter, Minkowski and de Sitter vacua. Numerical analyses indicate that some vacua of each type are stable against all small left-invariant deformations of the internal metric.

\vspace{-1.0cm}
\let\thefootnote\relax\footnote{
\noindent
{\small {\sl \bf  Keywords:} Kaluza-Klein vacua; flux compactifications; connections with skew torsion; unstable Einstein metrics; Standard Model gauge group. \vspace{0.15cm}
}
}
\addtocounter{footnote}{-1}

\end{titlepage}

\pagenumbering{roman}
\renewcommand{\baselinestretch}{1}\normalsize
\tableofcontents
\renewcommand{\baselinestretch}{1.19}\normalsize

\newpage

\pagenumbering{arabic}

\section{Introduction and overview of results}
\label{SectionIntroduction}

\subsection*{Introduction}

In the usual Kaluza-Klein framework, the gauge group in four dimensions is identified with the isometry group of a vacuum metric on the internal space $K$. To obtain the gauge group of the Standard Model,
\[
\GSM \; = \; (\SU(3) \times \SU(2) \times \U(1))/\ZZ_6 \ ,
\]
the internal space must have dimension at least seven  \cite{Witten}. In the minimal dimension, vacua with these symmetries, up to discrete quotients, are known from 11D supergravity compactified on coset spaces \cite{Witten, CDF}. Here we consider an eight-dimensional alternative, the simple Lie group $K = \SU(3)$, with $\GSM$ appearing in a different way.

The bi-invariant metric on $\SU(3)$ is Einstein with connected isometry group $(\SU(3) \times \SU(3))/\ZZ_3$. Jensen found a volume-preserving deformation of this metric 
that increases the scalar curvature $R_{g_K}$ monotonically \cite{Jensen}. As pointed out in \cite{Bap1}, these deformed metrics have connected isometry group precisely $\GSM$. Since $-R_{g_K}$ acts as a potential for the internal metric after reduction to 4D, the bi-invariant metric is unstable. This instability is not visible at second order \cite{Schwahn}, appearing only at third order in the deformation.

In \cite{Bap1} it was suggested that this instability is a desirable feature. It singles out the Standard Model gauge group within the larger $\SU(3) \times \SU(3)$, and allows some components of the internal metric to unravel and potentially leave the Planck scale. The difficulty is that, with the Einstein-Hilbert action alone, the instability runs away. The potential is unbounded from below along Jensen's deformation, and there is no vacuum with $\GSM$ isometries. Indeed, among the left-invariant metrics on $\SU(3)$ that are also invariant under right translations by $\U(2)$, the only Einstein metric is the bi-invariant one \cite{Coq}, \cite[eq.~(3.66)]{Bap1}. Additional physics is needed to stop the deformation. 

The purpose of this paper is to study a natural candidate: internal fluxes. The manifold $\SU(3)$ has the real cohomology of $S^3 \times S^5$, generated by the bi-invariant Cartan 3-form $H_0$ and by its Hodge dual, the 5-form $\star_0 H_0$. 
So it is natural to add to the higher-dimensional theory a 3-form field strength $H$ and a 5-form field strength $G$, with internal fluxes cohomologous to multiples of $H_0$ and $\star_0 H_0$, as is common in flux compactifications of supergravity and string theories \cite{FreundRubin, DNP, DouglasKachru}. 
Our setting is informed by the Freund-Rubin compactifications \cite{FreundRubin}, where a flux of top degree on the internal space produces an anti-de Sitter vacuum with a positive Einstein internal metric. Here the fluxes have the intermediate degrees 3 and 5 on an 8-dimensional internal space. The 3-form flux introduces torsion into the metric connection, while the 5-form flux reduces this torsion and plays a Freund-Rubin role, raising the internal Einstein constant above the 4D one.
We also keep a higher-dimensional cosmological constant $\Lambda$, as in \cite{Bap1}. The new fields do go beyond the pure-metric philosophy of KK, but are economical additions suggested by the topology of the internal space $K$.

The main result of the paper is that, when the two flux forms $H$ and $G$ are added to the theory, there exist Kaluza-Klein flux vacua on $M_4 \times \SU(3)$ whose internal metric has connected isometry group exactly $\GSM$. Moreover, within the class of $\GSM$-invariant product metrics, the vacuum equations can be solved in closed form. The solutions form an explicit two-parameter family. The parameters are the shape of the internal metric, determined by the points of a fixed algebraic curve, and its overall size. This family of solutions contains a one-parameter subfamily of Minkowski vacua, and one subfamily of anti-de Sitter vacua with higher-dimensional cosmological constant $\Lambda = 0$. It also contains de Sitter vacua, all of them with $\Lambda > 0$.

Numerical investigations indicate that, along the one-parameter subfamilies, the vacua whose parameter exceeds a certain critical value are stable against all small left-invariant deformations of the internal metric. In these tests the fluxes are kept harmonic while the metric is deformed away from the $\GSM$-invariant family.

This paper studies the classical field equations of the higher-dimensional metric and of the two flux fields. It establishes the existence of $\GSM$-vacua and describes their parameterization. It does not investigate other properties of the vacua, or any quantum aspects of the theory. It also does not propose a mechanism to further deform the metric or connection at a different scale, in order to break the electroweak symmetries, i.e. to break the massless gauge group from  $\GSM$ to $\SU(3) \times \U(1)_{\mathrm{em}}$, as discussed in \cite{Bap1}. We now give a more detailed overview of the main results in the paper.

\subsection*{Overview of the main results}

\subsubsection*{The field equations as an Einstein condition with torsion}

Section \ref{SectionReduction} considers the Einstein-Hilbert action on $P = M_4 \times K$ with higher-dimensional cosmological constant $\Lambda$ and kinetic terms for $H$ and $G$. It looks for solutions of the field equations of the product form, with $g_P= g_M + g_K$ and purely internal fluxes $H_K$ and $G_K$. The field equations say that the fluxes must be harmonic on $(K, g_K)$, and so the 5-form $G_K$ is a constant multiple of $\star H_K$. Using this fact, theorem \ref{TheorVacuumEquations} shows that, when $|G_K| \leq |H_K|$, the Einstein equations on $P$ are equivalent to the pair of equations
\beq
\label{IntroTorsion}
\Ric_{g_M} \: = \: \lambda_M \, g_M \  \qquad \qquad  \ \ \Ric^\nabla \: = \: \lambda_K \, g_K  \ ,
\eeq
where the two Einstein constants are
\beq
\label{IntroConstants}
\lambda_M \: = \: \tfrac{1}{10} \big( 2\Lambda - |H_K|^2 - 2|G_K|^2 \big) \  \qquad \qquad \lambda_K \: = \: \lambda_M \: + \: \tfrac{1}{2} \, |G_K|^2 \ ,
\eeq
and the connection $\nabla = \nabla^{g_K} + \tfrac{1}{2}\, T$ on $TK$ has closed, totally skew torsion proportional to the flux 3-form, namely 
$T \: = \: \big( 1 - \frac{|G_K|^2}{|H_K|^2} \big)^{1/2} H_K$.

Without the flux 5-form, the torsion is just the 3-form $H_K$, $\nabla$ is the standard Bismut connection, and the internal and 4D Einstein constants coincide. A non-zero 5-form $G_K$ reduces the torsion and raises the internal Einstein constant above the 4D one. Every vacuum with higher-dimensional cosmological constant $\Lambda \leq 0$ is anti-de Sitter, and a 4D Minkowski vacuum requires $2\Lambda = |H_K|^2 + 2|G_K|^2$. Section \ref{SectionStability} shows that the vacua with left-invariant internal metric are exactly the critical points of
\beq
\label{IntroPotential}
V(g_K) \; = \; \frac{\kappa_P}{2 \, \kappa_M^2 \, \Vol(K, g_K)} \, \big( 2 \Lambda \, - \, R_{g_K} \, + \, \tfrac{1}{2} \, |H_K|^2 \, + \, \tfrac{1}{2} \, |G_K|^2 \big) \ ,
\eeq
with $g_K$ varying on the space $\ML$ of left-invariant metrics and the fluxes kept harmonic in their cohomology classes.

\subsubsection*{Flux forms on $\SU(3)$}

Section \ref{SectionFluxForms} describes the closed forms that carry the fluxes. The Cartan 3-form $H_0(u, v, w) = \langle [u, v], w\rangle$ is harmonic for every left-invariant metric that is also invariant under right translations by $\U(2)$ (proposition \ref{PropH0}). Since the cohomology of $\SU(3)$ is one-dimensional in degrees 3 and 5, the harmonic 5-forms are, for every Riemannian metric on $K$, the multiples of the Hodge dual of the harmonic 3-forms (lemma \ref{LemmaHarmonicFive}). On the $\SU(3) \times \U(2)$-invariant metrics, the harmonic 5-form $\star_g H_0$ is written explicitly in \eqref{StarGH0}. Unlike the harmonic 3-form, it moves when the metric changes.

\subsubsection*{Explicit description of the $\GSM$-invariant vacua}

Consider the manifold $K = \SU(3)$ equipped with a left-invariant metric that is also invariant under right translations by $\U(2)$. It is a naturally reductive space with respect to $\SU(3) \times \U(2)$ \cite{DatriZiller}  whose connected isometry group is precisely $\GSM$ (lemma \ref{LemmaIsometryGroup}). These metrics are characterized by three lengths $\ell_1$, $\ell_2$ and $\ell_3$, which are the scaling constants of the three components of the $\U(2)$-invariant decomposition $\su(3) = \mathfrak{u}(1) \oplus \su(2) \oplus \mm$. 

For these metrics, the vacuum equations \eqref{IntroTorsion} become three algebraic equations for the $\ell_j$, one for each irreducible summand of $\su(3)$. Defining the ratios $x = \ell_1/\ell_2$ and $y = \ell_3/\ell_2$, theorem \ref{TheoSolutions} says that the $\GSM$-invariant vacua that are not bi-invariant are parameterized by the points $(x, y) \neq (1, 1)$ of the curve $\Gamma$ formed by the solutions with $x, y > 0$ of the equation
\[
3x^4y^4 - 4x^2y^6 + 2x^2y^4 - 2x^2y^2 - 2x^2 - y^4 + 6y^2 - 2 \: = \: 0 \ ,
\]
together with a size $\ell_2$ that satisfies the explicit inequality $\ell_2^{-4} \geq \sigma(x, y)$, where $\sigma$ is the rational function \eqref{DefinitionSigma}. The corresponding vacua have internal metrics with lengths $ (x\ell_2\,, \ell_2\,, y\ell_2)$,  flux 3-form $H_K = \pm H_0$, and flux 5-form $G_K$ proportional to $\star_g H_0$. The higher-dimensional cosmological constant $\Lambda$ and the two Einstein constants $\lambda_K$ and $\lambda_M$ of the solution are also given explicitly in terms of $(x, y, \ell_2)$. Every  $\GSM$-invariant vacuum solution  that is not bi-invariant arises in this way, up to the rescalings of lemma \ref{LemmaScaling}.

The curve $\Gamma$ is the union of two branches $\Gamma_\pm$ given by $x^2 = X_\pm(y)$, which intersect at the bi-invariant metric $x = y = 1$. The vacua with $|G_K| < |H_K|$ correspond exactly to the half-branch $\Gamma_+ \cap \{y > 1\}$ (lemma \ref{LemmaSigmaRootBranches}). On these vacua $\ell_2 < \ell_3 < \ell_1$, by lemma \ref{LemmaRelativeInternalLengths}, which means that the internal isospin directions are the shortest and the hypercharge direction is the longest.

Proposition \ref{PropMinkowskiSlices2} then says that, for each point $(x, y) \neq (1, 1)$ on the algebraic curve, there is at most one Minkowski vacuum and at most one vacuum with $\Lambda = 0$, as $\ell_2$ varies. On the half-branch $\Gamma_+ \cap \{y > 1\}$ both types of vacua exist. Since $x$ is a function of $y$ on this half-branch, the two subfamilies are curves $\ell_2 = \ell_2(y)$, defined for every $y > 1$. As $y \rightarrow 1^+$, both converge to bi-invariant vacua with $|G_K| = |H_K|$.
For fixed $(x, y)$, the vacua with $\ell_2$ smaller than the Minkowski value $\ell_2^{\rm Mink}$ are anti-de Sitter, while the vacua with larger $\ell_2$ are de Sitter (remark \ref{RemarkDeSitter}).

\subsubsection*{Stability}

Section \ref{SectionStability} fixes the cohomology classes of the fluxes and computes the potential \eqref{IntroPotential} on the set of $\GSM$-invariant metrics, where it becomes an explicit function of the lengths $\ell_1, \ell_2, \ell_3$. It then reports numerical investigations of the stability of the two families of vacua, the Minkowski and the $\Lambda = 0$ ones, when the internal metric is varied both along the three length directions, and along the full 36-dimensional space of left-invariant metrics. The results suggest that, along each family, the vacua beyond a transition point $y > y_c$ are local minima of the potential, up to isometries, while those with $y < y_c$ are saddle points.

\section{Field equations of product vacua}
\label{SectionReduction}

\subsection{The action and its field equations}
\label{SectionAction}

On the 12-dimensional manifold $P = M_4 \times K$ we consider the action functional
\beq
\label{Action}
\mathcal{E} (g_P, H , G) \; = \; \frac{1}{2 \,\kappa_P} \int_P \Big( R_{g_\PPP} \, - \, 2 \Lambda \, - \, \tfrac{1}{2} |H|^2_{g_\PPP} \, - \, \tfrac{1}{2} |G|^2_{g_\PPP} \Big) \, \vol_{g_\PPP} \ ,
\eeq
where $g_P$ is a Lorentzian metric of signature $(-, +, \ldots, +)$, and $H$ and $G$ are closed 3- and 5-forms on $P$ with fixed de Rham cohomology class. The gravitational part is the Einstein-Hilbert action with cosmological constant, as in \cite{Bap1}, where the coefficient of the term $|N|^2$ in the action \cite[eq.~(3.2)]{Bap1} is set to zero. For a $p$-form $\omega$ we use the norm 
\beq
\label{NormForm}
|\omega|^2 \; := \; \tfrac{1}{p!}\; \omega_{A_1 \cdots A_p} \; \omega^{A_1 \cdots A_p} \  ,
\eeq
and define the symmetric 2-tensor
\beq
\label{CircProduct}
(\omega \circ \omega)_{AB} \; := \; \tfrac{1}{(p-1)!}\; \omega_{A\, C_2 \cdots C_p} \ \omega_B^{\ \ C_2 \cdots C_p} \ .
\eeq
So the metric trace and the diagonal of $\omega \circ \omega$ satisfy
\beq
\label{PropertiesCircProduct}
\tr_{g_\PPP} (\omega \circ \omega) \;= \; p\, |\omega|^2 \qquad \qquad \ \ (\omega \circ \omega)(X, X) \;= \; |\iota_X \omega|^2
\eeq
for every vector $X$. When the form $\omega$ on $P$ is pulled back from the factor $K$, as will be the case for the fluxes, $|\omega|^2 \geq 0$ and $\omega \circ \omega$ only has components along that factor.

\begin{lemma}
\label{LemmaFieldEquations}
The field equations of \eqref{Action} are
\beq
\label{FormEquations}
\dd H \: = \: \dd \star_\PPP H \: = \: 0 \qquad \qquad \dd G \: = \:  \dd \star_\PPP G  \: =\: 0  \ ,
\eeq
where $\star_\PPP$ is the Hodge operator of $g_P$, together with the Einstein-like equation
\beq
\label{EinsteinTraceReversed}
\Ric_{g_P} \; = \; \tfrac{\Lambda}{5} \, g_P \: + \: \tfrac{1}{2} \, ( H \circ H \: + \: G \circ G ) \: - \: \tfrac{1}{10}\, (\, |H|^2 \, + \, 2\,  |G|^2\, )\, g_P \ .
\eeq
\end{lemma}

\subsection{Product vacua}
\label{SectionProductVacua}

We look for solutions $(g_P, H, G)$ of the field equations of the simple form
\beq
\label{ProductAnsatz}
g_P \; = \; g_M + g_K \  \ \qquad \quad H \; = \; \pi_K^\ast \, H_K \ \  \qquad \quad G \; = \; \pi_K^\ast \, G_K \ .
\eeq
Here $g_M$ is a Lorentzian metric on $M_4$, the Riemannian metric $g_K$ on $K$ is independent of the point in $M_4$, the map $\pi_K: P \rightarrow K$ is the projection, and $H_K$ and $G_K$ are closed 3- and 5-forms on $K$. These are purely internal fluxes, and we assume that $H_K \neq 0$. We refer to these type of solutions as vacuum solutions.

\begin{lemma}
\label{LemmaHarmonicFluxes}
The equations \eqref{FormEquations} for $H$ and $G$ hold for the ansatz \eqref{ProductAnsatz} if and only if $H_K$ and $G_K$ are harmonic on $(K, g_K)$. In this case, $G_K = c \star_\KKK H_K$ for a real constant $c$, and
\beq
\label{FluxRatio}
|c| \; = \; \frac{|G_K|_{g_\KKK}}{|H_K|_{g_\KKK}} \; =: \;  r
\eeq
at every point of $K$ where $H_K \neq 0$.
\end{lemma}
This lemma characterizes which type of flux forms appear in vacuum solutions. The next step is to understand which type of internal and 4D metrics appear in vacua, and how they are related to the flux forms.
\begin{proposition}
\label{PropProductVacua}
The configuration \eqref{ProductAnsatz}, with harmonic fluxes, satisfies the Einstein equations \eqref{EinsteinTraceReversed} if and only if:
\begin{itemize}
\item[(i)] the function $|H_K|^2 + 2\, |G_K|^2$ is constant on $K$;
\item[(ii)] the metric on $M_4$ is Einstein, $\Ric_{g_M} = \lambda_M \, g_M$, with
\beq
\label{c0}
\lambda_M \; = \; \tfrac{1}{10} \big( 2\Lambda \, - \, |H_K|^2 \, - \, 2\, |G_K|^2 \big) \ ;
\eeq
\item[(iii)] the metric on $K$ satisfies
\beq
\label{InternalEquation}
\Ric_{g_K} \; = \; \tfrac{1}{2} \big( H_K \circ H_K \: + \: G_K \circ G_K \big) \: + \: \lambda_M \, g_K \ .
\eeq
\end{itemize}
\end{proposition}
Thus, we get an Einstein 4D metric, and an internal metric that is not quite Einstein, in the usual sense. For solutions with vanishing fluxes, the two metrics must be Einstein with the same constant $\Lambda / 5$.

\subsection{Vacua with two Einstein constants}
\label{SectionVacuumEquations}

The fact that $G_K$ is a multiple of $\star_\KKK H_K$ leads to a simplified form of the internal equation \eqref{InternalEquation}, in which the two fluxes combine into the torsion of a metric connection. To describe that, we need two algebraic facts. The first one concerns the Hodge dual.

\begin{lemma}
\label{LemmaHodgeIdentity}
For every $p$-form $\omega$ on an oriented Riemannian manifold $(K, g)$,
\beq
\label{HodgeIdentity}
(\star \omega) \circ (\star \omega) \; = \; |\omega|^2\, g \: - \: \omega \circ \omega \ .
\eeq
\end{lemma}

The second fact is a standard formula for the Ricci tensor of a metric connection with totally skew torsion \cite{IP, FI}. For a 3-form $T$ on $(K, g)$, let $\nabla$ be the connection defined by
\beq
\label{TorsionConnection}
g(\nabla_X Y, Z) \; = \; g(\nabla^g_X Y, Z) \: + \: \tfrac{1}{2}\, T(X, Y, Z) \ .
\eeq
where $\nabla^g$ is the Levi-Civita connection. Then $\nabla$ is compatible with $g$ and its torsion is the vector-valued 2-form $T(X, Y, \cdot)^\sharp$. As usual, its Ricci tensor is defined from the curvature by $\Ric^\nabla(Y, Z) = \sum_j g\big(R^\nabla(e_j, Y) Z, e_j \big)$, for an orthonormal basis $\{e_j\}$. Then $\Ric^\nabla$ can be expressed in terms of the Ricci tensor of $\nabla^g$ and the torsion form:
\begin{lemma}
\label{LemmaRicciTorsion}(cf. \cite{IP, FI})
The Ricci tensor of the connection \eqref{TorsionConnection} is
\beq
\label{RicciTorsion}
\Ric^\nabla \; = \; \Ric_g \: - \: \tfrac{1}{2}\, T \circ T \: - \: \tfrac{1}{2}\, \dd^\ast T \ ,
\eeq
where $\dd^\ast$ is the codifferential for $g$. So $\Ric^\nabla$ is symmetric if and only if $T$ is co-closed.
\end{lemma}
To compare with \cite{IP, FI}, write $T(X, Y)$ for the vector $T(X, Y, \cdot)^\sharp$. Then, by \eqref{CircProduct}, the quadratic term in the Ricci formula of \cite[sec.~2]{FI} is
\[
\tfrac{1}{4}\, \sum\nolimits_j g\big(T(e_j, X), \, T(Y, e_j)\big) \; = \; - \tfrac{1}{2}\, (T \circ T)(X, Y) \ .
\]
Having established the necessary algebraic facts, we now state the main result of this section. It derives from proposition \ref{PropProductVacua}, after simplifying the internal equation \eqref{InternalEquation}.
\begin{theorem}
\label{TheorVacuumEquations}
Let $g_K$ be a Riemannian metric on $K = \SU(3)$, and let $H_K \neq 0$ and $G_K$ be harmonic 3- and 5-forms, respectively. Then the product configuration \eqref{ProductAnsatz} is a solution of the field equations of \eqref{Action} if and only if $|H_K|$ is constant on $K$ and
\begin{align}
\label{FourDEquation}
\Ric_{g_M} \; &= \; \lambda_M \, g_M \  & \lambda_M \; &= \; \tfrac{1}{10} \big( 2\Lambda - |H_K|^2 - 2 |G_K|^2 \big) \  \linebr
\label{TorsionEinstein}
\Ric_{g_K} + \tfrac{1}{2} (r^2 - 1)\, H_K \circ H_K  \; &= \; \lambda_K \, g_K \  & \lambda_K \; &= \; \lambda_M \: + \: \tfrac{1}{2} \, |G_K|^2  \ .
\end{align}
When $r = |G_K|/|H_K| \leq 1$, equation \eqref{TorsionEinstein} can be interpreted as $\Ric^\nabla =  \lambda_K \, g_K$, where 
\beq
\label{ConnectionWithTorsion}
\nabla \ :=\  \nabla^{g_K} \; + \; \tfrac{1}{2}\, \sqrt{1 - r^2}\; H_K \ 
\eeq
is a metric connection on $TK$ with totally skew torsion. 
\end{theorem}

Thus, the internal space of flux solutions are Einstein manifolds for metric connections with closed  skew torsion, in the sense of \cite{AgricolaFerreira}. The internal and 4D Einstein constants can be different only when the 5-form flux $G_K$ is non-zero. We collect some additional remarks on this result.

\begin{remark}
\label{RemarkSign}
By \eqref{FourDEquation}, the 4D part of the flux solution is anti-de Sitter, Minkowski or de Sitter when $2\Lambda$ is smaller than, equal to, or larger than $|H_K|^2 + 2|G_K|^2$. Every flux solution with $\Lambda \leq 0$ is anti-de Sitter, while a Minkowski one requires $\Lambda = \frac{1}{2} |H_K|^2 + |G_K|^2 > 0$. 
This is consistent with the general no-go theorems for flux compactifications \cite{GibbonsNoGo, MaldacenaNunez}, which exclude Minkowski and de Sitter vacua on compact internal spaces when the higher-dimensional potential is non-positive, as it is here for $\Lambda \leq 0$.
For 4D Minkowski solutions the internal Einstein constant is $\lambda_K = \frac{1}{2} |G_K|^2$, which is positive when $G_K \neq 0$, and vanishes when $G_K = 0$, as in remark \ref{RemarkBismut}. 
\end{remark}

\begin{remark}
\label{RemarkFreundRubin}
The relation $\lambda_K - \lambda_M = \frac{1}{2} |G_K|^2$ between the two Einstein constants is reminiscent of the standard Freund-Rubin mechanism \cite{FreundRubin, DNP}. In that mechanism, a flux of top degree $F$ on an internal space of dimension $k$ has $F \circ F = |F|^2\, g_K$. So its stress tensor is pure trace, and it raises the internal Einstein constant above the external one by $\frac{1}{2} |F|^2$. Here, $G_K$ has degree 5 on an 8-manifold and $G_K \circ G_K = |G_K|^2\, g_K - r^2\, H_K \circ H_K$, from lemma \ref{LemmaHodgeIdentity}. The pure-trace part plays the Freund-Rubin role, while the rest cancels part of the stress tensor of the 3-form flux.
\end{remark}

\begin{remark}
\label{RemarkEightForm}
One could also add to the action \eqref{Action} the kinetic term of an 8-form field strength $F$, for example, so a genuine Freund-Rubin flux on $K$. Its harmonic representatives are $F_K = c\, \vol_{g_K}$, with $c$ constant, so that $F_K \circ F_K = |F_K|^2\, g_K$. The derivation of theorem \ref{TheorVacuumEquations} would then leave equation \eqref{TorsionEinstein} and the torsion unchanged, and only modify the two Einstein constants to
\[
\lambda_M \; = \; \tfrac{1}{10} \big( 2\Lambda - |H_K|^2 - 2|G_K|^2 - \tfrac{7}{2}\, |F_K|^2 \big) \  \qquad \qquad \lambda_K \; = \; \lambda_M \: + \: \tfrac{1}{2}\, |G_K|^2 \: + \: \tfrac{1}{2}\, |F_K|^2 \ .
\]
Hence the $\GSM$-invariant vacua of section \ref{SectionU2Vacua} persist, with the same shapes, lengths and fluxes $H_K$ and $G_K$. At fixed internal geometry, the constants  $\lambda_M$ and $\Lambda$ of a solution would decrease by $\frac{1}{2} |F_K|^2$ and $\frac{3}{4} |F_K|^2$, respectively. Since this extension does not change the set of internal vacua  geometries, for simplicity we do not include it here. Structurally, however, this variant is appealing, since we now have fluxes in every non-trivial cohomology degree of $K$, counting $\Lambda$ as the degree zero flux.
\end{remark}

\begin{remark}
\label{RemarkBismut}
Without a 5-form flux, $r = 0$ and the torsion of $\nabla$ is exactly the 3-form flux. Then $\nabla$ is the Bismut connection of $(g_K, H_K)$ \cite{Bismut, FI}, and \eqref{TorsionEinstein} says that it is Einstein with the same constant as the 4D metric, $\lambda_K = \lambda_M$. When this constant vanishes, $(g_K, H_K)$ is a Bismut Ricci-flat pair.
The 5-form flux reduces the torsion by the factor $\sqrt{1 - r^2}$. When $|G_K| = |H_K|$ that factor vanishes and the internal metric is Einstein for the Levi-Civita connection. Since the only $\U(2)$-invariant Einstein metrics on $\SU(3)$ are the bi-invariant ones \cite{Bap1}, the anisotropic $\U(2)$-invariant vacua of section \ref{SectionU2Vacua} all have $|G_K| \neq |H_K|$.
\end{remark}

\subsection{Scaling symmetry}
\label{SectionScaling}

The vacuum equations have a simple scaling symmetry, which reduces the number of essential parameters from three to two.

\begin{lemma}
\label{LemmaScaling}
Let $t > 0$. If a configuration \eqref{ProductAnsatz} with metric $g_M + g_K$ and fluxes $(H_K , G_K)$ is a solution of the field equations of \eqref{Action} with constant $\Lambda$, then the configuration with metric $t\, (g_M + g_K)$ and fluxes $(t \, H_K, t^2\, G_K)$ is a solution with constant $\Lambda/t$.
\end{lemma}

\section{Left-invariant metrics on $\SU(3)$}
\label{SectionMetrics}

\subsection{Conventions}
\label{SubsectionConventions}

We regard $\su(3)$ as the space of traceless, anti-Hermitian $3\times 3$ matrices, with the $\Ad$-invariant inner product
\beq
\label{InnerProduct}
\langle u, v \rangle \; := \; 2 \, a^2 \, \Tr(u^\dag v) \ ,
\eeq
where $a > 0$ is a fixed length, as in \cite{Bap5, Bap6}. A convenient $\langle\, , \rangle$-orthonormal basis is
\beq
\label{Basis}
v_j \; := \; \frac{i}{2a} \, \lambda_j \ , \qquad j = 1, \ldots, 8 \ ,
\eeq
where the $\lambda_j$ are the Gell-Mann matrices. Then $[v_j, v_k] = - \frac{1}{a} \sum_l f_{jkl} \, v_l$, where the $f_{jkl}$ are the usual totally antisymmetric structure constants of $\su(3)$, with $f_{123} = 1$, $f_{458} = f_{678} = \frac{\sqrt{3}}{2}$, and $f_{147} = f_{246} = f_{257} = f_{345} = - f_{156} = - f_{367} = \frac{1}{2}$. We denote by $v^\LL$ the left-invariant vector field on $K$ determined by $v \in \su(3)$, and by $\{ \theta^j \}$ the left-invariant coframe dual to $\{v_j^\LL\}$. Since $\dd\theta^l(u^\LL, v^\LL) = - \theta^l([u, v]^\LL)$, the Maurer-Cartan equations read
\beq
\label{MaurerCartan}
\dd \theta^l \; = \; \frac{1}{2a} \, \sum\nolimits_{j, k} f_{jkl} \; \theta^j \wedge \theta^k \ .
\eeq
We will also use the abbreviations $\theta^{jk} := \theta^j \wedge \theta^k$, $\theta^{jkl} := \theta^j \wedge \theta^k \wedge \theta^l$, and so on.

A left-invariant metric $g$ on $K$ is determined by its value on $\su(3)$. As in \cite{Bap5}, we can write it as
\beq
\label{DefinitionAlpha}
g(u, v) \; = \; \langle \alpha^{-1} u, \, \alpha^{-1} v \rangle
\eeq
for a unique automorphism $\alpha$ of $\su(3)$ that is positive and symmetric with respect to $\langle \, , \rangle$. Then the vectors 
\[
V_j \; := \; \alpha(v_j)
\]
 form a $g$-orthonormal basis of $\su(3)$, which can of course be extended to a left-invariant trivialization of $TK$. Taking the determinant of the matrix $
g_{jk}  :=  g(v_j, v_k)  =  (\alpha^{-2})_{jk}$, the Riemannian volume of $(K, g)$ can be written as 
\beq
\label{Volume}
\Vol(K, g) \; = \; \sqrt{\det g} \;  \Vol(K, \langle\, ,\rangle) \; = \; 256 \sqrt{3}\, \pi^5 \, a^8 \, \sqrt{\det g}  \ .
\eeq
The value of $\Vol(K, \langle\, ,\rangle)$ follows from Macdonald's formula \cite{Macdonald}, which gives $16\sqrt{3}\, \pi^5$ for the metric $\Tr(u^\dag v)$, after rescaling of all lengths by the factor $\sqrt{2}\, a$ coming from \eqref{InnerProduct}.

The Ricci tensor of a left-invariant metric is left-invariant. For a unimodular group, it is given in terms of a $g$-orthonormal basis $\{V_j\}$ of the Lie algebra by \cite[cor.~7.38]{Besse}
\beq
\label{RicciGeneral}
\Ric_g(u, u) \; = \; - \tfrac{1}{2} \, \sum\nolimits_{j} \big| [u, V_j] \big|_g^2 \: - \: \tfrac{1}{2} \, B(u, u) \: + \: \tfrac{1}{4} \, \sum\nolimits_{j,k} g\big( [V_j, V_k], u \big)^2 \ ,
\eeq
where $B(u, v) = \Tr(\ad_u \circ \ad_v)$ is the Killing form. For $\su(3)$ we have $B(u, v) = 6 \, \Tr(uv) = - \frac{3}{a^2} \langle u, v \rangle$. The trace of \eqref{RicciGeneral} is the scalar curvature \cite{Milnor, Besse}
\beq
\label{ScalarCurvatureGeneral}
R_g \; = \; - \tfrac{1}{4}\, \sum\nolimits_{j,k} \big| [V_j, V_k] \big|_g^2 \: - \: \tfrac{1}{2} \, \sum\nolimits_j B(V_j, V_j) \ ,
\eeq
which is formula (3.55) of \cite{Bap1}. For the bi-invariant metric $g = \langle \, , \rangle$ these formulas give $\Ric = \frac{3}{4a^2} \langle \, , \rangle$ and $R = 6/a^2$.

\subsection{Metrics invariant under $\U(2)$}
\label{SectionU2Metrics}

The Lie algebra $\su(3)$ splits into the $\langle\, , \rangle$-orthogonal subspaces
\beq
\label{Splitting}
\su(3) \; = \; \uu(1) \oplus \su(2) \oplus \mm \ ,
\eeq
where $\uu(1) = \mathrm{span}\{v_8\}$, $\su(2) = \mathrm{span}\{v_1, v_2, v_3\}$, and $\mm = \mathrm{span}\{v_4, \ldots, v_7\}$.
The sum $\uu(2) = \uu(1) \oplus \su(2)$ is the Lie algebra of the subgroup $\U(2) \subset \SU(3)$ formed by the matrices $\mathrm{diag}(A, \det A^{-1})$ with $A \in \U(2)$, and then $\mm$ is its $\langle\, , \rangle$-orthogonal complement. The Lie brackets of the different summands satisfy
\beq
\label{Brackets}
[\uu(1), \uu(2)] = 0 \  \qquad [\su(2), \su(2)] = \su(2) \  \qquad [\uu(2), \mm] \subset \mm \  \qquad [\mm, \mm] \subset \uu(2) \ .
\eeq
The adjoint action of $\U(2)$ on the three summands in \eqref{Splitting} is as follows. It is trivial on $\uu(1)$. On $\su(2)$ it is the adjoint representation of $\SU(2)$, on which the centre of $\U(2)$ acts trivially. Writing the elements of $\mm$ as
\beq
\label{MElements}
X_\phi \; = \; \begin{pmatrix} 0 & \phi \\ - \phi^\dag & 0 \end{pmatrix} \ , \qquad \phi \in \CC^2 \ ,
\eeq
the element $h = \diag(A, \det A^{-1})$ acts by $h X_\phi h^{-1} = X_{(\det A)\, A \, \phi}$. So $\mm \simeq \CC^2$ is a complex doublet on which the centre of $\U(2)$ acts non-trivially. In Kaluza-Klein models, it can play the role of the Higgs doublet. It is identified with the tangent space at the origin of $ \SU(3)/\U(2) \simeq \CC P^2$. The three summands are irreducible real representations of $\U(2)$. 

\begin{lemma}
\label{LemmaU2Metrics}
A left-invariant metric $g$ on $K$ is invariant under right translations by $\U(2)$ if and only if the automorphism $\alpha$ of $\su(3)$ defined in \eqref{DefinitionAlpha} commutes with $\Ad_h$ for all $h \in \U(2)$. This happens precisely when
\beq
\label{U2Metrics}
\alpha \: = \: \ell_1^{-1} \, P_{\uu(1)} \: + \: \ell_2^{-1}\, P_{\su(2)} \: + \: \ell_3^{-1}\, P_{\mm} \qquad \quad  g \: = \:  \ell_1^2  \: \langle , \rangle \, |_{\uu(1)}  \: + \:  \ell_2^2  \: \langle , \rangle \, |_{\su(2)}  \: + \: \ \ell_3^2  \: \langle , \rangle \, |_{\mm} 
\eeq
for positive constants $\ell_1, \ell_2, \ell_3$, where $P$ is the orthogonal projection and $|$ the restriction.
\end{lemma}

The manifold $K$ with such a metric is a naturally reductive space with respect to $\SU(3) \times \U(2)$ \cite{DatriZiller}. A $g$-orthonormal basis of $\su(3)$ is then
\beq
\label{U2Frame}
V_8 \, = \, \ell_1^{-1}\, v_8 \ , \qquad V_j \, = \, \ell_2^{-1}\, v_j \ \ (j = 1, 2, 3) \ , \qquad V_k \, = \, \ell_3^{-1}\, v_k \ \ (k = 4, \ldots, 7) \ .
\eeq
It follows that the volume \eqref{Volume} of $K$ equipped with such a metric is
\beq
\label{U2Volume}
\Vol(K, g) \; = \; \ell_1 \, \ell_2^3 \,  \ell_3^4 \   \Vol(K, \langle\, ,\rangle) \ .
\eeq

By the $\U(2)$-invariance and Schur's lemma, the Ricci tensor of the metric \eqref{U2Metrics} is a multiple of $g$ on each of the three summands of \eqref{Splitting}, and these summands are $\Ric_g$-orthogonal. The three multiples were obtained in \cite[sec.~3.7]{Bap1}:
\beq
\label{RicciU2}
2\, a^2 \: \Ric_g  \; = \; \frac{3\, \ell_1^2}{2\, \ell_3^4} \; g \, |_{\uu(1)}  \; + \; \Big( \, \frac{1}{ \ell_2^2}\, +\,  \frac{\ell_2^2}{2 \, \ell_3^4} \, \Big) \; g \, |_{\su(2)}  
 \; + \; \Big(\, \frac{3}{\ell_3^2} \, - \, \frac{3\,(\ell_1^2 + \ell_2^2)}{4\,  \ell_3^4}\, \Big) \; g \, |_{\mm}   \ .
\eeq
Taking the metric trace, the scalar curvature is
\beq
\label{ScalarCurvatureU2}
R_g \; = \; \frac{3}{2 a^2} \left( \frac{1}{\ell_2^2} \: + \: \frac{4}{\ell_3^2} \: - \: \frac{\ell_1^2 + \ell_2^2}{2\, \ell_3^4} \right) \ .
\eeq
This agrees with formula (3.65) of \cite{Bap1} after the change of variables $\lambda_j = 2 a^2 \ell_j^2$. There, the $\U(1)$ factor sits in the upper-left corner of the matrices, which is related to the present choice by an inner automorphism of $\su(3)$. It also agrees with the formula $R_g = \frac{3}{4a^2}(9 - \mu^2)$ of \cite{Bap5} for $\ell_1 = \mu$ and $\ell_2 = \ell_3 = 1$. 

The unstable TT-deformation of the bi-invariant metric discussed in \cite{Bap1}, originally found by Jensen in \cite{Jensen}, corresponds to
\beq
\label{JensenFamily}
(\ell_1, \ell_2, \ell_3) \; = \; \ell \, (e^{s}, \, e^{-s}, \, e^{s/2}) \ .
\eeq
For $s > 0$, the isospin directions shrink and the hypercharge and $\mm$ directions grow.

\subsection{The isometry groups}
\label{SectionIsometryGroup}

The following lemma is the precise version of the statement that these metrics have the Standard Model group as isometry group \cite{Bap1}. Its proof in appendix \ref{AppendixProofsMetrics} rests on a theorem of Ochiai and Takahashi saying that for a compact, connected, simple Lie group $K$ with a left-invariant metric, every isometry in the identity component of the isometry group is a composition of a left translation and a right translation \cite[thm.~1]{OchiaiTakahashi}.

\begin{lemma}
\label{LemmaIsometryGroup}
Let $g$ be a left-invariant metric on $K$ that is invariant under right translations by $\U(2)$ and is not bi-invariant, i.e.\ such that $\ell_1$, $\ell_2$ and $\ell_3$ are not all equal in \eqref{U2Metrics}. Then the connected isometry group of $(K, g)$ is
\beq
\label{IsometryGroupU2}
\Iso_0(g) \; = \; (\SU(3) \times \U(2))/\ZZ_3 \; \simeq \; (\SU(3) \times \SU(2) \times \U(1))/\ZZ_6 \; = \; \GSM \ ,
\eeq
acting by $k \mapsto h_1 \, k \, h_2^{-1}$ with $h_1 \in \SU(3)$ and $h_2 \in \U(2)$.
\end{lemma}

For the bi-invariant metrics, the same argument gives $\mathfrak{h} = \su(3)$ and $\Iso_0(g) = (\SU(3) \times \SU(3))/\ZZ_3$. So the passage from a bi-invariant vacuum to a $\GSM$-vacuum breaks four of the sixteen isometry generators, namely the right translations generated by $\mm$. In a KK model, the four corresponding gauge bosons would then acquire masses, as discussed in \cite{Bap1}. We also note that $\Iso_0(g)$ preserves every harmonic form on $(K, g)$, since an isometry in the identity component acts trivially on cohomology and commutes with the Hodge operator. In particular, it will preserve the harmonic fluxes of section \ref{SectionFluxForms}.

\section{Flux forms on $\SU(3)$}
\label{SectionFluxForms}

This section describes the closed forms on $K$ that carry the fluxes and computes their harmonic representatives with respect to the $\SU(3) \times \U(2)$-invariant metrics of section \ref{SectionMetrics}. All the proofs are collected in appendix \ref{AppendixFluxForms}.

\subsection{Cohomology}
\label{SectionCohomology}

The real cohomology of $\SU(3)$ is an exterior algebra with two generators of degrees 3 and 5 \cite{Borel, MimuraToda}. In particular, $H^1$, $H^2$ and $H^4$ vanish, while $H^3$ and $H^5$ are one-dimensional. Since $K$ is compact and connected, every de Rham class has a left-invariant representative, obtained by averaging any representative over the left translations with the Haar measure. So the cohomology can be computed from the complex of left-invariant forms, which can be identified with $\Lambda^\ast \su(3)^\ast$ with the differential \eqref{MaurerCartan}. This is the Chevalley-Eilenberg complex of the Lie algebra \cite{ChevalleyEilenberg, Knapp}. By the same averaging argument, a left-invariant form that is exact is the differential of a left-invariant form.

With the conventions of section \ref{SubsectionConventions}, the Cartan 3-form is the bi-invariant form
\beq
\label{Cartan3Form}
H_0(u^\LL, v^\LL, w^\LL) \; := \; \langle [u, v], \, w \rangle \; = \; - \, \tfrac{1}{a}\, \sum\nolimits_{j < k < l} f_{jkl} \, \theta^{jkl} \ .
\eeq
It is closed by the Jacobi identity, and it is harmonic for the bi-invariant metric. Using that $\{ \theta^j\}$ is a $\langle, \rangle$-orthonormal coframe and that $\sum_{j<k<l} f_{jkl}^2 = 4$, its pointwise norm for the bi-invariant metric is $|H_0|^2_0 = 4/a^2$. 

Fix the orientation $\theta^1 \wedge \cdots \wedge \theta^8$ and let $\star_0$ be the Hodge operator of $\langle\, , \rangle$. Since $\star_0$ commutes with the Hodge Laplacian, the 5-form $\star_0 H_0$ is also harmonic. 
Since $H_0$ and $\star_0 H_0$ are both non-zero harmonic forms for the bi-invariant metric, their cohomology classes are non-zero, by Hodge theory. So $[H_0]$ generates $H^3(K; \RRR)$ and $[\star_0 H_0]$ generates $H^5(K; \RRR)$. By Poincaré duality, the pairing $([\alpha], [\beta]) \mapsto \int_K \alpha \wedge \beta$ between $H^3(K; \RRR)$ and $H^5(K; \RRR)$ is non-degenerate. Indeed,
\beq
\label{PairingH0}
\int_K H_0 \wedge \star_0 H_0 \; = \; \| H_0 \|_0^2 \; = \; |H_0|^2_0 \ \Vol(K, \langle\, ,\rangle)  \; = \; \frac{4}{a^2} \;  \Vol(K, \langle\, ,\rangle)  \ ,
\eeq
where $\| \cdot \|_0$ denotes the $L^2$-norm of the bi-invariant metric and $| \cdot |_0$ the pointwise norm.

\subsection{The Cartan 3-form on $\SU(3) \times \U(2)$-invariant metrics}
\label{SectionCartanU2}

By \eqref{Brackets}, the structure constants $\langle [v_j, v_k], v_l \rangle$ vanish unless the three indices are in $\su(2)$, or two of them are in $\mm$ and the third is in $\uu(2)$. So the Cartan 3-form splits into three components,
\beq
\label{H0Components}
H_0 \; = \; H^{(1)} + H^{(2)} + H^{(3)} \ ,
\eeq
where $H^{(1)} = -\frac{1}{a}\, \theta^{123}$ has its three legs in $\su(2)$, $H^{(2)}$ has one leg in $\su(2)$ and two in $\mm$, and $H^{(3)}$ has one leg in $\uu(1)$ and two in $\mm$. Each component is invariant under $\Ad_{\U(2)}$, because $H_0$ and the splitting \eqref{Splitting} are invariant.

For a $\GSM$-invariant metric \eqref{U2Metrics}, the coframe dual to \eqref{U2Frame} is $\{ \ell_2 \theta^j, \ell_3 \theta^k, \ell_1 \theta^8\}$, with $j = 1, 2, 3$ and $k = 4, \ldots, 7$. So a monomial $\theta^I = \theta^{j_1} \wedge \cdots \wedge \theta^{j_p}$ with $p_1$ legs in $\uu(1)$, $p_2$ legs in $\su(2)$,  and $p_3$ legs in $\mm$, has norm
\beq
\label{NormScaling}
|\theta^I|_g^2 \; = \; \ell_1^{-2p_1}\, \ell_2^{-2p_2}\, \ell_3^{-2p_3} \, |\theta^I|_0^2 \ .
\eeq
By definition, the three components of $H_0$ have $(p_1, p_2, p_3) = (0, 3, 0)$, $(0, 1, 2)$ and $(1, 0, 2)$, respectively. Their norms for the bi-invariant metric are 
\[
|H^{(1)}|_0^2\; = \;  \frac{1}{a^2} \qquad \qquad  |H^{(2)}|_0^2 \;=\; |H^{(3)}|_0^2 \; =\; \frac{3}{\, 2a^2} \ .
\]
This can be recognized by counting the structure constants. One coefficient $f_{123} = 1$ for $H^{(1)}$. Six coefficients $\pm \frac{1}{2}$ with one index in $\{1, 2, 3\}$ and two indices in $\{4, \ldots, 7\}$ for $H^{(2)}$. And two coefficients $\frac{\sqrt{3}}{2}$ with the index 8 for  $H^{(3)}$. The three components are pointwise orthogonal for every $\GSM$-invariant metric, since they have legs in different blocks. So their squared norms add and \eqref{NormScaling} gives
\beq
\label{NormH0U2}
a^2  \,|H_0|_g^2 \; = \; \frac{1}{\ell_2^6} \: + \: \frac{3}{2\, \ell_2^2 \, \ell_3^4} \: + \: \frac{3}{2\, \ell_1^2 \, \ell_3^4} \ .
\eeq
The three terms are the contributions $a^2 |H^{(s)}|^2_g$ of the three components. When the isospin directions are short compared with the others, $\ell_2 < \ell_1, \ell_3$, the first term dominates.

The following result will be used repeatedly below.
\begin{proposition}
\label{PropH0}
Every closed left-invariant 3-form on $K$ that is invariant under $\Ad_{\U(2)}$ is a multiple of the Cartan form $H_0$. In particular, none of the three components $H^{(s)}$ is closed. Moreover, $H_0$ is harmonic for every $\GSM$-invariant metric \eqref{U2Metrics}.
\end{proposition}

\subsection{Harmonic representatives and the 5-form}
\label{SectionHarmonic}

This section studies the $g$-harmonic representatives of the cohomology 3-class $[H_0]$ and 5-class $[ \star_0\, H_0]$, when the metric $g$ is allowed to move away from the bi-invariant one.
The following first observation relates the two representatives and holds for every metric on $K$, left-invariant or not.

\begin{lemma}
\label{LemmaHarmonicFive}
Let $g$ be a Riemannian metric on $K$, and let $h_g$ be the $g$-harmonic 3-form representing $[H_0]$. Then the $g$-harmonic 5-form representing $c\, [\star_0 H_0]$ is
\beq
\label{HarmonicFiveForm}
c \; \frac{\| H_0 \|_0^2}{\| h_g \|^2} \ \star_g h_g \ , \qquad \quad \ \  \text{with} \ \ \  \| h_g \|^2 \; := \; \int_K h_g \wedge \star_g h_g \ ,
\eeq
for any $c \in \RRR$. The number $\| H_0 \|_0^2$ is given by \eqref{PairingH0} and \eqref{Volume}.
\end{lemma}

For left-invariant metrics, the harmonic representative of $[H_0]$ can be described algebraically. Let $\dd \Omega^2_L := \dd \big(\Lambda^2 \su(3)^\ast \big)$ be the space of exact left-invariant 3-forms. Since the cohomology groups satisfy $H^1(\su(3)) = H^2(\su(3)) = 0$, the differential is injective on $\Lambda^1 \su(3)^\ast$ and its image is the kernel of $\dd$ on $\Lambda^2 \su(3)^\ast$. So $\dim \dd \Omega^2_L = 28 - 8 = 20$. The next lemma will be important in section \ref{SectionStability}.

\begin{lemma}
\label{LemmaHarmonicProjection}
Let $g$ be a left-invariant metric and $\pi_g$ the $g$-orthogonal projection of $\Lambda^3 \su(3)^\ast$ onto $\dd \Omega^2_L$. Then the harmonic representative of $[H_0]$ is $h_g = H_0 - \pi_g(H_0)$, which has the smallest pointwise norm among all the left-invariant representatives of $[H_0]$.
\end{lemma}

For the $\U(2)$-invariant metrics, proposition \ref{PropH0} says that the Cartan 3-form $H_0$ is always $g$-harmonic, and hence $\pi_g(H_0) = 0$. 
This contrasts with the 5-form $\star_0 H_0$, which is no longer harmonic away from the bi-invariant metric, as we will see.

\subsubsection*{Harmonic 5-forms}

Let $g$ be a $\SU(3) \times \U(2)$-invariant metric, as in \eqref{U2Metrics}. By proposition \ref{PropH0}, the Cartan 3-form $H_0$ is $g$-harmonic. Since $H^3(K; \RRR)$ is one-dimensional, every $g$-harmonic 3-form is a constant multiple of $H_0$. As in the proof of lemma \ref{LemmaHarmonicFive}, the Hodge operator commutes with the Hodge Laplacian and $H^5(K; \RRR)$ is one-dimensional, so every $g$-harmonic 5-form is a constant multiple of $\star_g H_0$. We will now write $\star_g H_0$ explicitly and show that it is not proportional to $\star_0 H_0$.  

For a $\SU(3) \times \U(2)$-invariant metric, the coframe dual to the $g$-orthonormal frame \eqref{U2Frame} is $\{ \ell_2 \theta^j, \ell_3 \theta^k, \ell_1 \theta^8\}$, with $j = 1, 2, 3$ and $k = 4, \ldots, 7$. A monomial $\theta^I = \theta^{j_1} \wedge \cdots \wedge \theta^{j_p}$ with $p_1$ legs in $\uu(1)$, $p_2$ legs in $\su(2)$, and $p_3$ legs in $\mm$, then satisfies 
\beq
\label{HodgeU2}
\star_g \, \theta^I \; = \; \frac{\ell_1\, \ell_2^3 \ell_3^4}{\ell_1^{2p_1}\, \ell_2^{2p_2}\, \ell_3^{2p_3}}   \; \star_0 \, \theta^I \ ,
\eeq
where $\star_0$ is the Hodge operator of the bi-invariant metric $\langle , \rangle$ on $K$. This follows from \eqref{NormScaling} and \eqref{U2Volume} through the calculation
\[
\int_K \theta^I \wedge \star_g \,\theta^I \, =\,  \int_K |\theta^I |^2_g \; \vol_g  \, = \,   \frac{\ell_1\, \ell_2^3 \ell_3^4}{\ell_1^{2p_1}\, \ell_2^{2p_2}\, \ell_3^{2p_3}} \, \int_K |\theta^I |^2_0 \;  \vol_0 \, = \,  \frac{\ell_1\, \ell_2^3 \ell_3^4}{\ell_1^{2p_1}\, \ell_2^{2p_2}\, \ell_3^{2p_3}} \, \int_K \theta^I \wedge \star_0 \,\theta^I \ .
\]
Applying \eqref{HodgeU2} to the three components of $H_0$, as described in \eqref{H0Components}, we get that
\beq
\label{StarGH0}
\star_g H_0 \; = \; \ell_1 \ell_2^3 \ell_3^4 \; \Big( \frac{1}{\ell_2^6}\, \star_0 H^{(1)} \: + \: \frac{1}{\ell_2^2 \, \ell_3^4}\, \star_0 H^{(2)} \: + \: \frac{1}{\ell_1^2 \, \ell_3^4}\, \star_0 H^{(3)} \Big) \ .
\eeq
The three weights inside the bracket coincide only for bi-invariant metrics. So, unlike the harmonic 3-form, the harmonic 5-form changes with the metric. For a metric that is not bi-invariant, $\star_g H_0$ is not a multiple of $\star_0 H_0$. Both forms are closed, but $\star_0 H_0$ is not co-closed with respect to $g$.

\section{The $\GSM$-invariant vacuum solutions}
\label{SectionU2Vacua}

In this section we find all the product vacua of the action \eqref{Action} with $\GSM$-invariant internal metrics. 
We first write the vacuum equations of theorem \ref{TheorVacuumEquations} as three algebraic equations, one for each irreducible summand of $\su(3)$ under $\U(2)$. Then we solve them in closed form (theorem \ref{TheoSolutions}), and describe the algebraic curve which determines the shape of the internal metric of the solutions. Finally, in section \ref{SectionSlices}, we describe two one-parameter families of vacua of special interest: the Minkowski vacua, and the vacua with higher-dimensional cosmological constant $\Lambda = 0$. All the proofs are collected in appendix \ref{AppendixProofsU2}.

\subsection{The block equations}
\label{SectionBlockEquations}

Both sides of the Einstein equation \eqref{TorsionEinstein} are diagonal in the orthonormal frame \eqref{U2Frame}, and only depend on one value on each of the three summands $\uu(1)$, $\su(2)$ and $\mm$ of $\su(3)$. Indeed, the left-invariant tensors $\Ric_g$ and $H_0 \circ H_0$ on $K$ can be identified with symmetric tensors on $\su(3)$ that are invariant under $\Ad_{\U(2)}$, since $g$ and $H_0$ are invariant. By Schur's lemma, on each irreducible summand of \eqref{Splitting} an invariant symmetric bilinear form is a multiple of $g$, and the bilinear form vanishes on pairs of vectors in different summands, because these are inequivalent representations. The values of $\Ric_g$ were already given in \eqref{RicciU2}. Those of $H_0 \circ H_0$ follow from a counting argument.

\begin{lemma}
\label{LemmaHHBlocks}
On the vectors $V_8$, $V_1$ and $V_4$ of \eqref{U2Frame}, the value of $a^2\, (H_0 \circ H_0) (V_j, V_j)$ is, respectively, 
\beq
\label{HHBlocks}
\frac{3}{2\, \ell_1^2\, \ell_3^4} \ , \qquad \quad \frac{1}{\ell_2^6} \, + \, \frac{1}{2\, \ell_2^2\, \ell_3^4} \ , \qquad \quad \frac{3}{4} \Big( \frac{1}{\ell_2^2 \, \ell_3^4} \, + \, \frac{1}{\ell_1^2 \,\ell_3^4} \Big) \ .
\eeq
\end{lemma}
This lemma determines the three $\SU(3) \times \U(2)$-invariant components of the tensor $H_0 \circ H_0$. Bringing them together with the three components of $\Ric_g$ in \eqref{RicciU2}, we can write the algebraic version of the Einstein equation \eqref{TorsionEinstein}.
\begin{proposition}
\label{PropBlockEquations}
Let $g$ be a $\SU(3) \times \U(2)$-invariant internal metric of the form \eqref{U2Metrics}. Consider fluxes of the form $H_K = \pm H_0$ and $G_K = c \star_g H_0$, with $c \in \RRR$. Then the product configuration \eqref{ProductAnsatz} is a vacuum of \eqref{Action} with cosmological constant $\Lambda$ if and only if the 4D metric satisfies $\Ric_{g_M} = \lambda_M\, g_M$, with $\lambda_M = \lambda_K - \frac{1}{2}\, r^2 |H_0|^2_g$, and
\begin{align}
\label{BlockU1}
\frac{3\, \ell_1^2}{4\, \ell_3^4} \: - \: \frac{3\, (1 - r^2)}{4\, \ell_1^2 \ell_3^4} \; &= \; a^2 \lambda_K \ , \\[0.3em]
\label{BlockSU2}
\frac{1}{2\, \ell_2^2} + \frac{\ell_2^2}{4\, \ell_3^4} \: - \: \frac{1 - r^2}{2} \, \Big( \frac{1}{\ell_2^6} + \frac{1}{2\, \ell_2^2 \ell_3^4} \Big) \; &= \; a^2 \lambda_K \ , \\[0.3em]
\label{BlockM}
\frac{3}{2\, \ell_3^2} - \frac{3\, (\ell_1^2 + \ell_2^2)}{8\, \ell_3^4} \: - \: \frac{3\, (1 - r^2)}{8\, \ell_3^4} \, \Big( \frac{1}{\ell_2^2} + \frac{1}{\ell_1^2} \Big) \; &= \; a^2 \lambda_K \ .
\end{align}
Here $r := |c|$ and the constant $\lambda_K$ is
\beq
\label{LambdaBlock}
 \lambda_K \; = \; \tfrac{1}{10} \big( \, 2 \, \Lambda \: - \: (1 - 3\, r^2 )\, |H_0|^2_g  \, \big) \ .
\eeq
\end{proposition}
The next step is to describe the solutions of these equations.

\subsection{The vacuum solutions}
\label{SectionSolutions}

We now state the main result of the section: an explicit parameterization of the product vacua that are $\GSM$-invariant. The parameterization is expressed in terms of the following two functions of  real variables:
\begin{align}
P(x, y) \; &:= \; 3x^4y^4 - 4x^2y^6 + 2x^2y^4 - 2x^2y^2 - 2x^2 - y^4 + 6y^2 - 2      \label{AlgebraicCurveEquation}  \linebr
\sigma(x,y) \; &:= \;  \frac{x^2 \, (3x^2 - 4y^2 + 1)}{1 - x^2}  \ . \label{DefinitionSigma}
\end{align}

\begin{theorem}
\label{TheoSolutions}
Let $x, y, \ell_2 > 0$ be real numbers with $(x, y) \neq (1, 1)$ such that
\beq
P(x, y) \; = \; 0 \  \ \qquad \qquad  \ \  \ell_2^{-4} \; \geq \; \sigma(x, y) \ .
\eeq
Then the $\SU(3) \times \U(2)$-invariant metric $g$ on $K$ determined by the lengths
\beq
\label{SolutionLengths}
(\ell_1, \ell_2, \ell_3) \; = \; \, \big( x \, \ell_2 , \,  \ell_2  , \, y \, \ell_2  \big)  \ ,
\eeq
together with the two flux forms
\begin{align}
H_K \; &= \; \pm \, H_0      \label{Solution3Form}     \linebr
G_K \; &= \; \pm \, \sqrt{1 - \sigma\, \ell_2^4} \;\, \star_g H_0 \ , \label{Solution5Form}
\end{align}
together with any metric $g_M$ on $M_4$ with $\Ric_{g_M} = \lambda_M\, g_M$, defines a product vacuum of the functional \eqref{Action} with higher-dimensional cosmological constant
\beq
\label{SolutionLambda}
 \Lambda \; = \; 5\, \lambda_K \: - \: \big( 2 - 3\, \sigma\, \ell_2^4 \big)\, \frac{2x^2 y^4 + 3x^2 + 3}{4\, a^2 \, x^2\, y^4 \, \ell_2^6} \ ,
\eeq
and Einstein constants of theorem \ref{TheorVacuumEquations} given by
\beq
\label{SolutionEinsteinConstants}
\lambda_K \; = \;  (1 - \sigma)\: \frac{ 2y^4 + 1}{4 \, a^2 \, y^4\, \ell_2^2}   \  \qquad \qquad \lambda_M \; = \;  \lambda_K \: - \:  \big( 1 - \sigma\, \ell_2^4 \big)\, \frac{2x^2 y^4 + 3x^2 + 3}{4 \, a^2 \, x^2 \,  y^4 \, \ell_2^6}  \ .
\eeq
The flux energies of this vacuum solution satisfy $|G_K|^2/|H_K|^2 = 1 - \sigma \, \ell_2^4$. Moreover, every $\SU(3) \times \U(2)$-invariant vacuum with $H_K \neq 0$ whose internal metric is not bi-invariant is obtained in this way, up to the rescalings of lemma \ref{LemmaScaling}.
\end{theorem}

\begin{remark}
\label{RemarkSolutions}
The signs in \eqref{Solution3Form} and \eqref{Solution5Form} can be chosen independently, since $H \mapsto - H$ and $G \mapsto - G$ are independent symmetries of the action functional. The function $\sigma(x, y)$ is well defined on the curve $P(x, y)=0$ with $x, y > 0$ except at the point $(x, y) = (1,1)$. This point corresponds to bi-invariant flux vacua, but the formulas in the theorem do not apply because of the ill-defined $\sigma$. For bi-invariant flux vacua with $\ell_1 = \ell_2=  \ell_3 = \ell$, every length $\ell > 0$ and every constant $r \geq 0$ give a vacuum with flux forms $H_K = \pm H_0$ and $G_K = \pm\, r\, \ell^2 \star_0 H_0$, with constants
\beq
\label{BiInvariantConstants}
\lambda_K \; = \; \frac{3}{4 a^2} \Big( \frac{1}{\ell^2} \, - \, \frac{1 - r^2}{\ell^6} \Big) \  \qquad
\Lambda \; = \; 5\, \lambda_K \, - \,  \frac{2( 3 r^2 - 1 )}{a^2 \ell^6} \  \qquad
\lambda_M \; = \; \lambda_K \, - \, \frac{2\, r^2}{a^2 \ell^6} \ ,
\eeq
and with flux energies satisfying $|G_K|^2 / |H_K|^2 = r^2$.
\end{remark}

The proof of theorem \ref{TheoSolutions} and the last remark is given in appendix \ref{AppendixProofTheorem}. 
To read the formulas of the theorem, it may help to note that, by \eqref{NormH0U2},
\beq
\label{NormH0xy}
a^2 |H_0|^2_g \; = \; \frac{1}{\ell_2^6} \Big( 1 + \frac{3}{2 y^4} + \frac{3}{2 x^2 y^4} \Big) \; = \; \frac{2x^2 y^4 + 3x^2 + 3}{2\, x^2 y^4 \, \ell_2^6} \ .
\eeq

\subsection{The vacua algebraic curve}
\label{SectionAlgebraicCurve}

By theorem \ref{TheoSolutions}, the $\GSM$-invariant product vacua are shaped by the points of the curve
\beq
\label{DefinitionAlgebraicCurve}
\Gamma \; := \; \big\{ (x, y) \, : \, x, y > 0 \ \ \text{and} \ \ P(x, y) = 0 \big\} \ ,
\eeq
except the point $(1, 1)$. Now we study in more detail this curve and the sign of $\sigma(x, y)$ on it. This sign decides whether $|G_K| < |H_K|$, i.e.\ whether the vacuum equations can be read as an Einstein condition for the connection with torsion \eqref{ConnectionWithTorsion}.

As a polynomial in $X = x^2$, we have 
\[
P(x, y) \; =\;  3y^4 X^2 \, -\,  2 \, (2y^6 - y^4 + y^2 + 1)\, X \,- \, (y^4 - 6y^2 + 2) \ .
\]
So its two roots are 
\beq
\label{RootBranches}
X_\pm(y) \; = \; \frac{2y^6 - y^4 + y^2 + 1 \, \pm \, (y^2 - 1) \sqrt{4y^8 + 4y^6 + 12y^4 + 4y^2 + 1}}{3\, y^4} \ .
\eeq
They are analytic functions of $y$ that coincide only at $y = 1$.  Since $X = x^2$, only the positive roots define points $(x, y)$ in $\Gamma$. The sign choice in $X_\pm(y)$ defines two separate branches of $\Gamma$. For each branch, we want to determine the domain of $y$ that produces positive roots and hence points in $\Gamma$.
\begin{lemma}
\label{LemmaRootBranches}
The curve $\Gamma$ is the union of two branches, $\Gamma_\pm := \{ x^2 = X_\pm(y) \}$, which are defined for $y^2 > 3 - \sqrt{7}$ and $0 < y^2 < 3 + \sqrt{7}$, respectively, and intersect at $(x, y)= (1, 1)$.
\end{lemma}
The node point $(1, 1)$ divides the curve $\Gamma$ into four arcs, or half-branches, which we denote by $\Gamma_\pm^{\,y > 1} := \Gamma_\pm \cap \{y > 1\}$ and $\Gamma_\pm^{\,y < 1} := \Gamma_\pm \cap \{y < 1\}$. We want to determine the sign of the function $\sigma(x, y)$ over each of these half-branches, because it determines which of the flux norms is bigger, $|H_K|$ or $|G_K|$.
\begin{lemma}
\label{LemmaSigmaRootBranches}
On $\Gamma$, the function $\sigma(x, y)$ is positive on the half-branch $\Gamma_+^{\,y > 1}$; it is not defined at $(x,y)=(1,1)$; and it is negative elsewhere. So the vacua of theorem \ref{TheoSolutions} with $|G_K| < |H_K|$ are exactly those with $(x,y)$ lying on that half-branch.
\end{lemma}
Now we determine more properties of the vacua on the half-branch $\Gamma_+^{\,y > 1}$, such as the relative lengths of the hypercharge and isospin directions in $\su (3)$ when measured with the vacuum metrics.
\begin{lemma}
\label{LemmaRelativeInternalLengths}
 On the curve's half-branch $\Gamma_+^{\,y > 1}$,  we have $x > y > 1$ and $0 < \sigma (x, y) < 1$. In particular, the associated vacuum solutions have internal lengths satisfying $\ell_2  <  \ell_3  <  \ell_1$. 
\end{lemma}

\subsection{Minkowski vacua and vacua with $\Lambda = 0$}
\label{SectionSlices}

This section studies two one-parameter families of vacua of special interest: the Minkowski vacua with $\lambda_M = 0$, and the vacua with  higher-dimensional cosmological constant $\Lambda = 0$. 

For a general product vacuum, theorem \ref{TheorVacuumEquations} gives the relations $\lambda_M = \lambda_K - \frac{1}{2} |G_K|^2$ and $2 \Lambda = 10\, \lambda_M + |H_K|^2 + 2 |G_K|^2$. So the vanishing of these constants can be understood as balancing conditions between Einstein constants and the two flux energies. For the vacua with $\GSM$ isometries of theorem \ref{TheoSolutions}, these conditions become linear equations for the length $\ell_2^4$, defined at each point of the algebraic curve $\Gamma$.

\begin{corollary}
\label{CorMinkowskiSlices1}
Let $(x, y) \neq (1, 1)$ be a point of the curve $\Gamma$ of \eqref{DefinitionAlgebraicCurve}, denote $\sigma = \sigma(x, y)$, and consider the vacua of theorem \ref{TheoSolutions} arising from this point, with varying $\ell_2$. Such a vacuum is Minkowski iff $\lambda_K = \frac{1}{2}\, |G_K|^2$, i.e.\ iff
\beq
\label{MinkowskiCondition}
\ell_2^4 \, \big[ \, x^2 (2 y^4 + 1)(1 - \sigma) \: + \: \sigma \big( 2x^2 y^4 + 3x^2 + 3 \big) \big] \; = \; 2x^2 y^4 + 3x^2 + 3 \ .
\eeq
Such a vacuum has $\Lambda = 0$ iff $\lambda_K = \frac{1}{10} \big( 3 |G_K|^2 - |H_K|^2 \big)$, i.e.\ iff
\beq
\label{LambdaZeroCondition}
\ell_2^4 \, \big[ \, 5\, x^2 (2 y^4 + 1)(1 - \sigma) \: + \: 3\, \sigma \big( 2x^2 y^4 + 3x^2 + 3 \big) \big] \; = \; 2\, \big( 2x^2 y^4 + 3x^2 + 3 \big) \ .
\eeq
\end{corollary}

Now we determine when these equations for $\ell_2$ have positive solutions, for a given fixed point $(x, y)$ on the curve $\Gamma$, and how many solutions are there.

\begin{proposition}
\label{PropMinkowskiSlices2}
For each $(x, y) \neq (1, 1)$ in $\Gamma$, there is at most one Minkowski vacuum and one vacuum with $\Lambda = 0$, as $\ell_2$ varies. They exist if and only if the coefficient of $\ell_2^4$ in the corresponding equation is positive, and then its 5-form flux $G_K$ is non-zero. The vacua with $\Lambda = 0$ are anti-de Sitter, and the Minkowski vacua have $\Lambda > 0$.  When $(x, y)$ is in the half-branch $\Gamma_+^{\,y > 1}$, there is exactly one Minkowski vacuum and one $\Lambda = 0$ vacuum.
\end{proposition}

From now on we focus on solutions arising from the half-branch $\Gamma_+^{\,y > 1}$, for which $|G_K| < |H_K|$ by lemma \ref{LemmaSigmaRootBranches}, and the torsion interpretation of theorem \ref{TheorVacuumEquations} applies. This is also the half-branch where the stable vacua of section \ref{SectionStability} lie.

\begin{remark}
\label{RemarkDeSitter}
The family of product solutions in theorem \ref{TheoSolutions} also contains de Sitter vacua. Fix a point $(x, y)$ in the half-branch $\Gamma_+^{\,y > 1}$ and let $\ell_2^{\rm Mink}$ be the length $\ell_2$ of its Minkowski vacuum. By \eqref{SolutionEinsteinConstants}, all the vacua for $(x, y)$ have $\ell_2$ satisfying
\[
4\, a^2 x^2 y^4 \, \ell_2^6 \; \lambda_M \; = \; x^2 (2y^4 + 1)(1 - \sigma)\, \ell_2^4 \: - \: (1 - \sigma\, \ell_2^4)\, (2x^2 y^4 + 3x^2 + 3) \ .
\]
Since $0 < \sigma < 1$, by lemma \ref{LemmaRelativeInternalLengths}, the right-hand side is a strictly increasing function of $\ell_2$. It vanishes at $\ell_2^{\rm Mink}$ and is positive at the maximal length $\ell_2 = \sigma^{-1/4}$ allowed by the theorem, where $G_K = 0$. So the vacua with $\ell_2 < \ell_2^{\rm Mink}$ are anti-de Sitter, and those with $\ell_2^{\rm Mink} < \ell_2 \leq \sigma^{-1/4}$ are de Sitter. The latter have $\Lambda > 0$, by remark \ref{RemarkSign}.
\end{remark}

\subsubsection*{The bi-invariant limit}

On the half-branch $\Gamma_+^{\,y > 1}$, theorem \ref{TheoSolutions} starts with parameters $(y, \ell_2)$, takes $x = \sqrt{X_+(y)}$, and constructs a product metric and fluxes on $M_4 \times K$ that solve the vacuum field equations. When the parameters $(y, \ell_2)$ vary, so do the Einstein constant $\lambda_M$ of the solution and the higher-dimensional cosmological constant $\Lambda$ that fits it, by \eqref{SolutionEinsteinConstants} and \eqref{SolutionLambda}. Imposing $\lambda_M = 0$ or $\Lambda = 0$ gives one equation for $(y, \ell_2)$, and by proposition \ref{PropMinkowskiSlices2} this equation has exactly one solution $\ell_2$ for each $y > 1$. So the Minkowski family and the $\Lambda = 0$ family are curves $\ell_2 = \ell_2(y)$, defined for $y > 1$.

In the bi-invariant limit $y \rightarrow 1^+$,  by \eqref{RootBranches} we have that $x^2 = X_+(y) \rightarrow 1$. So the three lengths $\ell_1$, $\ell_2$ and $\ell_3$ tend to a common limit $\ell$. Moreover, a short computation yields
\[
X_+(y) - 1 \; = \; \frac{(y^2 - 1) \, \big( 2y^4 - 2y^2 - 1 + \sqrt{4y^8 + 4y^6 + 12y^4 + 4y^2 + 1} \big)}{3\, y^4} \ ,
\]
so that $(x^2 - 1)/(y^2 - 1) \rightarrow \frac{4}{3}$. Thus, dividing the numerator and the denominator of \eqref{OneMinusSigma} by $x^2 - 1$, we get that
$1 - \sigma  \rightarrow 1$, i.e. $\sigma(x,y) \rightarrow 0$ in the bi-invariant limit. 

This means that the sizes $\ell^4 = \ell_2^4 = E/D$ appearing in the proof of proposition \ref{PropMinkowskiSlices2} tend to $\frac{16}{15}$ for $\Lambda = 0$ and to $\frac{8}{3}$ for the Minkowski vacua. The ratio of flux energies, in turn, tends to $|G_K|^2/|H_K|^2 = 1 - \sigma \ell_2^4 \rightarrow 1$. So both families of vacua tend to the bi-invariant vacua of remark \ref{RemarkSolutions} with parameter $r = 1$, i.e. with $|G_K| = |H_K|$. 
As a check, the bi-invariant formulas \eqref{BiInvariantConstants} with $r = 1$ are equivalent to $a^2 \Lambda = \frac{15}{4 \ell^2} - \frac{4}{\ell^6}$ and to $a^2 \lambda_M = \frac{3}{4 \ell^2} - \frac{2}{\ell^6}$, which vanish precisely for the two values of $\ell^4$ found above.


\section{Scalar potential and stability}
\label{SectionStability}

In this section we write the vacuum equations as the critical point equations of a potential on the space $\ML$ of left-invariant metrics on $K$. We use this potential to study the stability of the product vacuum solutions of section \ref{SectionU2Vacua}. We first fix the cohomology classes of the fluxes, as in a given model, and write the potential in dimensionless form. Then we compute numerically the Hessian of the potential at the anisotropic vacua of proposition \ref{PropMinkowskiSlices2}, on the full 36-dimensional space $\ML$.

\subsection{The potential in the Einstein frame}
\label{SectionPotentialEF}

First, we restrict the action \eqref{Action} to the space of product metrics on $P = M_4 \times K$ with a left-invariant internal component. Then, following standard procedures, we re-define the 4D metric in order to obtain an action in the Einstein frame. The same procedure is described in \cite{Bap1} for the unrestricted action without fluxes. For a metric $g_P = g_M + g_K$ with $g_K$ independent of the point of $M_4$, we have $R_{g_P} = R_{g_M} + R_{g_K}$. For a left-invariant $g_K$, the functions $R_{g_K}$, $|H_K|^2$ and $|G_K|^2$ are constant along $K$, since the harmonic fluxes are also left-invariant by lemma \ref{LemmaHarmonicProjection}. So the fibre integral of the functional \eqref{Action} is
\[
\frac{\Vol(K, g_K)}{2 \kappa_P} \int_{M} \Big( R_{g_M} + R_{g_K} - 2 \Lambda - \tfrac{1}{2} |H_K|^2 - \tfrac{1}{2} |G_K|^2 \Big) \vol_{g_M} \ .
\]
The constant Weyl rescaling $g_M = \Omega^2 g_E$ with 
\beq
\label{ConstantWeylRescaling}
\Omega^2 \; := \;  \frac{\kappa_P}{\kappa_M  \, \Vol(K, g_K)} \ 
\eeq 
defines a new metric $g_E$ on $M_4$ whose gravitational term is in the Einstein form $\frac{1}{2 \kappa_M} R_{g_E}$, since in four dimensions $R_{g_M} \vol_{g_M} = \Omega^2 R_{g_E} \vol_{g_E}$. Moreover, the volume form rescales as $\vol_{g_M} = \Omega^4 \vol_{g_E}$, so the fibre integral of the action \eqref{Action} becomes
\beq
\label{ActionProductsEF}
{\mathcal E}(g_E, g_K) \; = \;  \int_{M} \Big( \frac{1}{2\, \kappa_M} \:  R_{g_E} \ - \ V(g_K) \Big) \: \vol_{g_E}  \ ,
\eeq
with
\beq
\label{Potential}
V(g_K) \; := \; \frac{\kappa_P}{2\, \kappa_M^2 \, \Vol(K, g_K)} \: \big( 2\, \Lambda \, - \, R_{g_K} \, + \, \tfrac{1}{2} |H_K|^2 \, + \, \tfrac{1}{2} |G_K|^2 \big) \ .
\eeq
Here $H_K$ and $G_K$ are taken to be the harmonic representatives, with respect to $g_K$, of fixed cohomology classes on $K$, as required by the action \eqref{Action}. So the only independent variables are $g_E$ and $g_K$. In fact, for a fixed $g_K$, lemma \ref{LemmaHarmonicProjection} says that the flux energy $ |H_K + \dd \beta|^2 + |G_K + \dd \gamma|^2$ is minimized by the harmonic representatives under variations by exact forms. So \eqref{Potential} is the potential for the internal metric obtained after minimizing over these variations. A strict local minimum of $V(g_K)$, up to isometries, is then also a strict local minimum of the potential in which the forms $ \beta$ and $\gamma$ are kept as independent fields.

\begin{proposition}
\label{PropPotential}
A left-invariant metric $g_K$ is a critical point of the potential \eqref{Potential} on the space $\ML$ of left-invariant metrics if and only if it satisfies the internal Einstein equation \eqref{InternalEquation} of proposition \ref{PropProductVacua} with constant $\lambda_M$ given by \eqref{c0}. At such a point,
\beq
\label{PotentialCritical}
V(g_K) \; = \; \frac{\kappa_P \; \lambda_M}{\kappa_M^2 \, \Vol(K, g_K)} \ ,
\eeq
and the 4D Einstein equation $\Ric_{g_E} = \kappa_M V\, g_E$ of the reduced theory is equivalent to $\Ric_{g_M} = \lambda_M\, g_M$. So the left-invariant product vacua of \eqref{Action} are exactly the critical points of $V$ on $\ML$, together with an Einstein metric on $M_4$ with the corresponding constant.
\end{proposition}

In particular, the potential $V$ has the sign of $\lambda_M$ at its critical points, and the vacuum is anti-de Sitter, Minkowski or de Sitter according as $V$ is negative, zero or positive.

\subsection{Flux classes and the dimensionless potential}
\label{SectionDimensionless}

\subsubsection*{The flux classes and the flux class ratio}

In theorem \ref{TheoSolutions}, the flux forms of vacuum solutions have variable cohomology class as one moves the parameters $(x, y, \ell_2)$. In a given KK model, however, one fixes the cohomology classes of the fluxes in the action \eqref{Action}, and the potential \eqref{Potential} is then a function of the internal metric alone. We write these classes as
\beq
\label{DefinitionEtas}
[H_K] \; = \; \eta_3\, [H_0] \ , \qquad \qquad [G_K] \; = \; \tfrac{1}{4}\, \eta_5 \, [\star_0 H_0] \ ,
\eeq
for real constants $\eta_3 \neq 0$ and $\eta_5$, where the factor $\frac{1}{4}$ simplifies the formulas below. Since $t g_K$ and $g_K$ have the same harmonic forms, the rescaling of lemma \ref{LemmaScaling} changes these constants to $(t \eta_3, t^2 \eta_5)$, and the cosmological constant to $\Lambda / t$. Thus, taking $t = 1/|\eta_3|$ and using the symmetries $H \mapsto -H$ and $G \mapsto -G$ of the action, every vacuum is the rescaling of a vacuum with $\eta_3 = \pm 1$, $|\eta_5| = \rho$ and cosmological constant $|\eta_3| \Lambda$, where
\beq
\label{Invariants}
\rho \; := \; \frac{|\eta_5|}{\eta_3^2}
\eeq
is invariant under these transformations. We call $\rho$ the flux class ratio, and these vacua the normalized vacua. The vacua of theorem \ref{TheoSolutions} are normalized, since $H_K = \pm H_0$. The internal metric of a general vacuum is $|\eta_3|$ times that of the corresponding normalized vacuum, from lemma \ref{LemmaScaling}, so its lengths $\ell_j$ rescale by $\sqrt{|\eta_3|}$ when compared to those of the normalized vacuum. Since the potential does not depend on the signs of the fluxes, from now on we take $\eta_3 = 1$ and $\eta_5 = \rho$.

Note that the KK model in this paper is fully classical. If the fluxes are quantized in $H^3(K; \mathbb{Z})$ and $H^5(K; \mathbb{Z})$, then $\eta_3$ and $\eta_5$ become integer multiples of flux quanta.

\subsubsection*{The potential in dimensionless form}

For a left-invariant metric $g$, let $\det g$ be the determinant of the matrix $g_{jk} = g(v_j, v_k)$ of section \ref{SubsectionConventions}, so that $\Vol(K, g) = \sqrt{\det g}\; \Vol(K, \langle\, , \rangle)$ by \eqref{Volume}. Let $h_g$ be the harmonic representative of $[H_0]$ of lemma \ref{LemmaHarmonicProjection}. Then $H_K = h_g$, since we have taken $\eta_3 = 1$. Moreover, the harmonic representative of $[G_K] = \tfrac{1}{4}\, \eta_5 \, [\star_0 H_0]$ can be calculated through lemma \ref{LemmaHarmonicFive} and \eqref{PairingH0} to be
\beq
\label{GeneralFluxes}
G_K \; = \; \frac{\rho}{a^2 |h_g|^2_g \, \sqrt{\det g}} \;\, \star_g h_g \ , \qquad \qquad  |G_K|^2_g \; = \; \frac{\rho^2}{a^4 \, |h_g|^2_g \, \det g} \ ,
\eeq
where we have used that  $\| h_g \|^2 =  |h_g|^2_g \; \Vol(K, g)$. Observe how the two flux energies respond in opposite ways to a change of the metric that preserves the volume. The energy of $H_K$ grows with $|h_g|_g$, while that of $G_K$ decreases with $|h_g|_g$. This competition allows the appearance of vacua (equilibrium points) with finite, non-zero fluxes. So the potential \eqref{Potential} on the space of left-invariant metrics can be written as
\begin{align}
\label{PotentialDimensionless}
V(g) \; &= \; \frac{\kappa_P}{2\, \kappa_M^2 \, a^2 \, \Vol(K, \langle\, , \rangle)} \; U(g) \ , \linebr
\label{UDefinition}
U(g) \; &:= \; \frac{1}{\sqrt{\det g}} \bigg( 2 a^2 \Lambda \, - \, a^2 R_g \, + \, \frac{1}{2} \, a^2 |h_g|^2_g \, + \, \frac{\rho^2}{2\, a^2 |h_g|^2_g \, \det g} \bigg) \ .
\end{align}
The last two terms in the bracket are $\frac{1}{2} a^2 |H_K|^2$ and $\frac{1}{2} a^2 |G_K|^2$. We work with $U(g)$ rather than $V(g)$ so that the numerical values calculated below are pure numbers, independent of the physical units of $\kappa_P$, $\kappa_M$ and $a$. Note that the constant $a$ has the dimensions of length, from \eqref{InnerProduct}. The two functions $V(g)$ and $U(g)$ have the same critical points, and their Hessians have the same signature.

\subsubsection*{The potential on $\SU(3) \times \U(2)$-invariant metrics}

On the $\GSM$-invariant metrics \eqref{U2Metrics}, the harmonic representative of the class $[H_0]$ is $h_g = H_0$, by proposition \ref{PropH0}. Formulas \eqref{U2Volume}, \eqref{ScalarCurvatureU2} and \eqref{NormH0U2} then give the exact expression for the potential
\beq
\label{PotentialU2}
U(\ell_1, \ell_2, \ell_3) \; = \; \frac{1}{\ell_1 \,\ell_2^3\, \ell_3^4} \left( 2 a^2 \Lambda \, - \, a^2 R_g \, + \, \frac{1}{2}\, a^2 |H_0|^2_g \, + \, \frac{\rho^2}{2\, a^2 |H_0|^2_g \; \ell_1^2\, \ell_2^6 \,\ell_3^8} \right) ,
\eeq
with
\[
a^2 R_g \; = \; \frac{3}{2} \left( \frac{1}{\ell_2^2} + \frac{4}{\ell_3^2} - \frac{\ell_1^2 + \ell_2^2}{2 \ell_3^4} \right) \ , \qquad \qquad a^2 |H_0|^2_g \; = \; \frac{1}{\ell_2^6} \: + \: \frac{3}{2\, \ell_2^2\, \ell_3^4} \: + \: \frac{3}{2\, \ell_1^2 \, \ell_3^4} \ .
\]
By the principle of symmetric criticality \cite{Palais}, every critical point of \eqref{PotentialU2} for varying $\ell_j$ is also a critical point of $U$ on the whole space $\ML$ of left-invariant metrics. This is true because $U$ is $\GSM$-invariant and the $\GSM$-invariant metrics are the fixed points of this compact group action on $\ML$. The stability of the critical points, however, has to be checked in all the directions of $\ML$, which is the purpose of section \ref{SectionStabilityResults}.

On the $\GSM$-invariant metrics, \eqref{U2Volume} says that $\sqrt{\det g} = \ell_1 \ell_2^3 \ell_3^4$, so formula \eqref{GeneralFluxes} gives $G_K = \rho\, \star_g H_0 / (a^2 |H_0|^2_g\, \ell_1\, \ell_2^3 \, \ell_3^4)$. For the vacua of theorem \ref{TheoSolutions}, comparing this coefficient of $\star_g H_0$ with the one appearing in \eqref{Solution5Form} yields an expression for the flux class ratio of the product vacuum solutions in terms of their parameters $(x, y, \ell_2)$:
\beq
\label{SolutionRho}
\rho \; = \; \sqrt{1 - \sigma \ell_2^4} \;\; a^2 |H_0|_g^2 \; \ell_1 \ell_2^3 \ell_3^4 \; = \; \sqrt{1 - \sigma \ell_2^4} \;\; \frac{\big(2x^2 y^4 + 3x^2 + 3 \big)\, \ell_2^2}{2\, x} \ .
\eeq
Here we used \eqref{NormH0xy} and the identity $\ell_1 \, \ell_2^3 \, \ell_3^4 = x \,y^4\, \ell_2^8$ coming from the definition of $x, y$.

\subsection{Stability of the $\GSM$-invariant vacua}
\label{SectionStabilityResults}

The two-parameter family of vacuum solutions of theorem \ref{TheoSolutions} was found within the three-dimensional family of $\SU(3) \times \U(2)$-invariant metrics on $K$. By proposition \ref{PropPotential} and section \ref{SectionDimensionless}, they are critical points of the potential $U(g)$ on the whole space $\ML$ of left-invariant metrics, but their stability depends on all the 36 directions of $\ML$, including those that break the right $\U(2)$-invariance. We would like to test the stability on $\ML$ numerically. Note that away from the $\U(2)$-invariant family, proposition \ref{PropH0} no longer applies, and the harmonic 3-form is the projection $h_g = H_0 - \pi_g(H_0)$ of lemma \ref{LemmaHarmonicProjection}. In this computation, the fluxes should be kept harmonic as the internal metric $g_K$ is deformed.

\subsubsection*{Numerical indications}

The author asked an LLM to investigate the second derivatives of $U(g)$ numerically, along the two families of vacua of proposition \ref{PropMinkowskiSlices2}, as the parameter $y > 1$ moves on the half-branch $\Gamma_+^{\,y > 1}$. The author asked the LLM to produce auditable Python scripts, which are attached to this paper as ancillary files, and to produce a short outline of the methods used, which is transcribed verbatim in appendix \ref{AppendixNumerics}. The results of this investigation should be read only as numerical indications relevant for further work. The main conclusions were the following.
\begin{itemize}[leftmargin=1.5em]
\item \emph{Within the $\U(2)$-invariant metrics.} The Hessian of the potential \eqref{PotentialU2} with respect to the three lengths $\ell_1, \ell_2, \ell_3$ has exactly one negative eigenvalue at the vacua with parameter $1 < y < y_c$ and none when $y > y_c$. So the vacua between the bi-invariant point and $y_c$ are saddle points of $U$. The transition happens at $y_c \simeq 1.107$ for the Minkowski vacua and at $y_c \simeq 1.046$ for the $\Lambda = 0$ ones. These are also the points where $\rho(y)$ attains its minimum, at $\rho \simeq 6.123$ and $\rho \simeq 4.085$, respectively.

\item \emph{On the whole space $\ML$.} We computed the full Hessian of $U$ at eight vacua of each family with $ y_c < y \leq 6$. At all of them, the Hessian is positive along all directions except for four zero modes. These zero modes are expected, since the pull-backs of the metric by right-translations determined by the group elements $h = \exp(t u)$, with $u$ in the four-dimensional space $\mm \subset \su(3)$, give isometric left-invariant metrics. This indicates that the vacua beyond $y_c$ are local minima of $U$ on $\ML$, up to isometries.

\item We found no evidence that the classical potential $U(g)$ can break the right $\U(2)$-invariance further, to a smaller subgroup. If confirmed, this would mean that electroweak symmetry breaking needs further ingredients.

\item \emph{Vacua with $|G_K| > |H_K|$.} We tested one vacuum with $y< 1$, and it was not stable. For $\rho = 16$ and $\Lambda = 0$, the half-branch $\Gamma_+^{\,y < 1}$ contains a vacuum with parameters $(\ell_1, \ell_2, \ell_3) \propto (0.435, 1, 0.674)$. It is a local minimum within the $\U(2)$-invariant metrics, but its Hessian on $\ML$ also has negative eigenvalues.

\item \emph{De Sitter vacua.} For fixed $y > y_c \simeq 1.107$ on the half-branch $\Gamma_+^{\,y > 1}$, the de Sitter vacua of remark \ref{RemarkDeSitter} seem to be local minima of $U$ for $\ell_2^{\rm Mink} < \ell_2 < \ell_c$, where $\ell_c$ is smaller than the maximal length $\sigma^{-1/4}$.  These de Sitter vacua are stable under small left-invariant deformations, but they are not global minima of the potential, since $V > 0$ at the vacuum solution while $V(e^{2s} g_K) \rightarrow 0$ as $s \rightarrow + \infty$. No stable de Sitter vacua were found for $1 < y < y_c$ or with $G_K = 0$.
\end{itemize}

It should be kept in mind that this stability analysis covers only the left-invariant deformations of the internal metric. Stability against the non-invariant modes requires a Lichnerowicz-type analysis with fluxes, as done for instance in the Freund-Rubin case \cite{BDM, BrownDahlen}, which we have not done here. The search for vacua was also restricted to $\U(2)$-invariant metrics, and we have not attempted a global search in the space $\ML$ of left-invariant metrics.

\vspace*{.5cm}

\section*{Acknowledgements}

\vspace*{-.2cm}

Free online AI tools, such as Grok, Claude and Gemini, were used to search the literature and provide feedback on an early version of the manuscript. Later, Claude Opus 5.5 provided assistance on many parts of the text and proofs. All mathematical arguments and reported results were derived or verified by the author, who takes full responsibility for the paper. As described in the text, the numerical analyses in subsection \ref{SectionStabilityResults} should be interpreted as indications for further work rather than verified computations.

\newpage

\addtocontents{toc}{\protect\setcounter{tocdepth}{1}}

\addtocontents{toc}{\cftpagenumbersoff{section}} 

\appendix
\appendixpage
\noappendicestocpagenum
\addappheadtotoc

\addtocontents{toc}{\cftpagenumberson{section}}

\section{Proofs for section \ref{SectionReduction}}
\label{AppendixProofsReduction}

\begin{proof}[\bf Proof of lemma \ref{LemmaFieldEquations}]
The derivation is quite standard (e.g. compare with \cite{DNP}). The equations $\dd H = 0 = \dd G$ hold by definition. Writing locally $H = \dd B$ and varying the potential, we get $\delta \int |H|^2 \vol = 2 \int \langle H, \dd \, \delta B \rangle \vol = 2 \int \langle \dd^\ast H, \delta B \rangle \vol$, which forces the equation of motion $\dd^\ast H = 0$. This is equivalent to the co-closedness conditions in \eqref{FormEquations} because the codifferential $\dd^\ast$ coincides with $\star_\PPP \dd \star_\PPP H$ up to a sign.

For the variation with respect to the inverse metric, we use $\delta \vol_{g} = - \frac{1}{2}\, g_{AB} \, \delta g^{AB} \vol_{g}$ and the standard formula $\delta (R\, \vol_g) = \big(R_{AB} - \frac{1}{2} R\, g_{AB}\big)\, \delta g^{AB} \, \vol_g$ + total divergence. For a $p$-form $\omega$ held fixed, the definition of the norm \eqref{NormForm} contains $p$ factors of the inverse metric, and the variation of each one gives the same contribution, so $\delta |\omega|^2 = \frac{p}{p!}\, \omega_{A C_2 \cdots} \omega_B^{\ \, C_2 \cdots}\, \delta g^{AB} = (\omega \circ \omega)_{AB} \, \delta g^{AB}$. Collecting terms, the equations of motion are
\beq
R_{AB} \: - \: \tfrac{1}{2} R \, g_{AB} \: + \: \Lambda \, g_{AB} \; = \; \tfrac{1}{2} \, (H \circ H)_{AB}\: +\: \tfrac{1}{2}\,  ( G\circ G)_{AB}   \: - \: \tfrac{1}{4} \,(  |H|^2  \, +\, |G|^2  )\,  g_{AB}  \ . \nonumber
\eeq
In dimension $D$, the metric trace of this equation gives
\[
\big(1 - \tfrac{D}{2}\big) R + D \Lambda \: =\:   \big( \tfrac{3}{2} - \tfrac{D}{4} \big)  |H|^2  \: +\:   \big( \tfrac{5}{2} - \tfrac{D}{4} \big) |G|^2   \ ,
\]
where we have used the degrees of $H$ and $G$. Solving for $R$ and substituting back, we get 
\beq
R_{AB} \; = \; \tfrac{2\Lambda}{D-2}\, g_{AB} \: + \:  \tfrac{1}{2}\,( H \circ H)_{AB} \: + \:  \tfrac{1}{2}\, (G \circ G)_{AB}  \: - \: \tfrac{1}{2(D-2)} \,  ( 2\, |H|^2 + 4\,   |G|^2 ) \, g_{AB} \ . \nonumber
\eeq
For $D = 12$, this is equation \eqref{EinsteinTraceReversed}.
\end{proof}

\vspace{.1cm}

\begin{proof}[\bf Proof of lemma \ref{LemmaHarmonicFluxes}]
For a product metric $g_P  =  g_M + g_K$, the Hodge dual of a form $\omega$ pulled back from $K$ is $\star_\PPP\, \pi_K^\ast \omega = \pm \, \pi_M^\ast \vol_{g_M} \wedge \pi_K^\ast (\star_\KKK \omega)$, where the sign depends only on the degrees and the orientation conventions. Since $\vol_{g_M}$ is a closed 4-form, $\dd\star_\PPP\, \pi_K^\ast \omega = \pm\, \pi_M^\ast \vol_{g_M} \wedge \pi_K^\ast (\dd \star_\KKK \omega)$, which vanishes if and only if $\dd \star_\KKK \omega = 0$. So the form equations \eqref{FormEquations} say that $H_K$ and $G_K$ are closed and co-closed on $(K, g_K)$, i.e.\ harmonic. Since $H^5(\SU(3); \RRR)$ is one-dimensional \cite{Borel, MimuraToda}, the space of harmonic 5-forms on $(K, g_K)$ is one-dimensional, by Hodge theory. The Hodge operator commutes with the Hodge Laplacian, so $\star_\KKK H_K$ is harmonic, and it is non-zero because $H_K$ is. Hence $G_K = c \star_\KKK H_K$ for a real constant $c$. Since $|\star_\KKK H_K| = |H_K|$ pointwise, we have $|G_K| = |c|\, |H_K|$.
\end{proof}

\vspace{.1cm}

\begin{proof}[\bf Proof of proposition \ref{PropProductVacua}]
For a product metric, the Ricci tensor is $\Ric_{g_\PPP} = \Ric_{g_\MMM} + \Ric_{g_\KKK}$, with no mixed components. Since the fluxes are pulled back from $K$, the tensors $H \circ H$ and $G \circ G$ only have components along $K$, and the norms satisfy $|H|^2_{g_\PPP} = |H_K|^2_{g_\KKK}$ and $|G|^2_{g_\PPP} = |G_K|^2_{g_\KKK}$. So both sides of \eqref{EinsteinTraceReversed} have no mixed components. The components along $M_4$ give the equation $\Ric_{g_M} = \lambda_M\, g_M$, with $\lambda_M = \frac{\Lambda}{5} - \frac{1}{10} |H_K|^2 - \frac{1}{5} |G_K|^2$, which is \eqref{c0}. The Ricci tensor $\Ric_{g_M}$ only depends on the point of $M_4$ and $\lambda_M$ only depends on the point of $K$, so $\lambda_M$ must be constant, which is condition (i). The components along $K$ give \eqref{InternalEquation}, with the same constant $\lambda_M$.
\end{proof}

\vspace{.1cm}

\begin{proof}[\bf Proof of lemma \ref{LemmaHodgeIdentity}]
For detailed background on the Hodge operator see \cite{Naber}, for example. Both sides of \eqref{HodgeIdentity} are symmetric bilinear forms, so it is enough to compare them on unit vectors $X$. Complete $X = e_1$ to an oriented orthonormal basis $\{e_j\}$ with dual basis $\{e^j\}$, and split $\omega = e^1 \wedge \alpha + \beta$, where $\alpha$ and $\beta$ do not contain $e^1$. Then $\iota_X \omega = \alpha$, and $|\omega|^2 = |\alpha|^2 + |\beta|^2$, since the two terms in $\omega$ have no monomials in common. On the other hand, $\star \omega = \star(e^1 \wedge \alpha) + \star \beta$, and the monomials of $\star(e^1 \wedge \alpha)$ do not contain $e^1$, while those of $\star \beta$ all contain $e^1$. Hence $\iota_X \star \omega = \iota_X \star \beta$, whose norm is $|\star \beta| = |\beta|$. Therefore 
\[
|\iota_X \star \omega|^2 = |\beta|^2 = |\omega|^2 - |\alpha|^2 = |\omega|^2 - |\iota_X \omega|^2 \ .
\]
By \eqref{PropertiesCircProduct}, this is just \eqref{HodgeIdentity} evaluated on $(X, X)$. Since $X$ is arbitrary, by linearity and polarization \eqref{HodgeIdentity} holds universally.
\end{proof}

\vspace{.1cm}

\begin{proof}[\bf Proof of theorem \ref{TheorVacuumEquations}]
Since $H_K$ and $G_K$ are harmonic, lemma \ref{LemmaHarmonicFluxes} says that the form equations \eqref{FormEquations} are satisfied and $G_K = \pm r \,  \star_\KKK H_K$ with constant $r$. But then $|G_K| = r |H_K|$, so condition (i) of proposition \ref{PropProductVacua} is equivalent to $|H_K|$ being constant. Condition (ii) is \eqref{FourDEquation}. For condition (iii), lemma \ref{LemmaHodgeIdentity} gives
\[
G_K \circ G_K \; = \; r^2 \big( |H_K|^2 \, g_K \, - \, H_K \circ H_K \big) \; = \; |G_K|^2\, g_K \: - \: r^2\, H_K \circ H_K \ .
\]
Substituting in \eqref{InternalEquation}, we get
\beq
\label{InternalEquation2}
\Ric_{g_K} \: - \: \tfrac{1}{2} \, (1 - r^2 )\, H_K \circ H_K \; = \; ( \lambda_M + \tfrac{1}{2} |G_K|^2 )\, g_K \; = \; \lambda_K\, g_K \ .
\eeq
This proves the ``if and only if" statement.
Now suppose that $r\leq 1$ and let $T = \sqrt{1 - r^2}\, H_K$. It is closed and co-closed, since $H_K$ is harmonic, and $\frac{1}{2}\, T \circ T = \frac{1}{2} (1 - r^2)\, H_K \circ H_K$. So the left-hand side of \eqref{InternalEquation2} is $\Ric^\nabla$, from lemma \ref{LemmaRicciTorsion}. 
\end{proof}

\vspace{.1cm}

\begin{proof}[\bf Proof of lemma \ref{LemmaScaling}]
For a constant $t$, the Ricci tensors of $t g_M$ and $t g_K$ are those of $g_M$ and $g_K$. The Hodge Laplacian of $t g_K$ is $t^{-1}$ times that of $g_K$, so both metrics have the same harmonic forms, and the fluxes $H_K' := t\, H_K$ and $G_K' := t^2\, G_K$ are still harmonic for $t g_K$. For a $p$-form $\omega$, the tensor $\omega \circ \omega$ of \eqref{CircProduct} contains $p - 1$ factors of the inverse metric, and $|\omega|^2$ contains $p$ of them. So, measured with $t g_K$, we have $H_K' \circ H_K' = H_K \circ H_K$ and $G_K' \circ G_K' = G_K \circ G_K$, while $|H_K'|^2 = |H_K|^2/t$ and $|G_K'|^2 = |G_K|^2/t$. Hence the constant \eqref{c0} becomes $\lambda_M/t$, and $(\lambda_M/t)\, (t g) = \lambda_M\, g$ on both factors. The three conditions of proposition \ref{PropProductVacua} are therefore preserved.
\end{proof}

\section{Proofs for section \ref{SectionMetrics}}
\label{AppendixProofsMetrics}

\begin{proof}[\bf Proof of lemma \ref{LemmaU2Metrics}]
The right translation $R_h(k) = kh$ commutes with left translations, so it maps left-invariant vector fields to left-invariant vector fields. At the identity, $\dd R_h (u) = \frac{\dd}{\dd t}\big|_{t=0}\, e^{tu} h = \dd L_h \big(\Ad_{h^{-1}} u\big)$, hence $(R_h)_\ast u^\LL = (\Ad_{h^{-1}} u)^\LL$. So $R_h^\ast g = g$ if and only if $g(\Ad_{h^{-1}} u, \Ad_{h^{-1}} v) = g(u, v)$ for all $u, v \in \su(3)$. Since $\Ad_h$ is orthogonal for $\langle\, , \rangle$, using \eqref{DefinitionAlpha} we get that $\alpha^{-2} \, \Ad_h = \Ad_h \, \alpha^{-2}$. By Schur's lemma, this means that $\alpha^{-2}$ acts as a scalar on each $\U(2)$-irreducible summand in decomposition \eqref{Splitting}. Since $\alpha$ is positive and symmetric, it acts on each summand as the positive square root of the inverse of that same scalar, and hence it commutes with $\Ad_h$.

Now let $\alpha$ be symmetric and commute with $\Ad_{\U(2)}$. Its eigenspaces are then $\U(2)$-invariant subspaces of $\su(3)$. Since the three summands of \eqref{Splitting} are irreducible and pairwise inequivalent, every invariant subspace is a sum of some of them. So $\alpha$ acts as a positive multiple of the identity on each summand, which is \eqref{U2Metrics}. Conversely, every such $\alpha$ commutes with $\Ad_{\U(2)}$, because each summand is invariant.
\end{proof}

\vspace{.1cm}

\begin{proof}[\bf Proof of lemma \ref{LemmaIsometryGroup}]
By the Ochiai-Takahashi theorem, every element of $\Iso_0(g)$ has the form $k \mapsto h_1 k h_2^{-1}$. Left translations are isometries, so such a map is an isometry if and only if the right translation by $h_2^{-1}$ is. By the proof of lemma \ref{LemmaU2Metrics}, this happens if and only if $\Ad_{h_2}$ commutes with $\alpha$. So $\Iso_0(g)$ is the image of $\SU(3) \times H_0$, where $H_0$ is the identity component of the closed subgroup $H = \{ h \in \SU(3) : \Ad_h \circ \alpha = \alpha \circ \Ad_h \}$.

The Lie algebra of $H$ is $\mathfrak{h} = \{ u \in \su(3) : [\ad_u, \alpha] = 0 \}$, the set of $u$ for which $\ad_u$ preserves the eigenspaces of $\alpha$. If the three lengths are distinct, these eigenspaces are $\uu(1)$, $\su(2)$ and $\mm$. If exactly two of them coincide, the eigenspaces of $\alpha$ are $\uu(2)$ and $\mm$, or $\su(2)$ and $\uu(1) \oplus \mm$, or $\uu(1)$ and $\su(2) \oplus \mm$. In each case $\ad_{\uu(2)}$ preserves those eigenspaces, by \eqref{Brackets}, hence $\uu(2) \subset \mathfrak{h}$. 

Conversely, let $u = u' + u''$ with $u' \in \uu(2)$ and $u'' \in \mm$, and suppose that $u \in \mathfrak{h}$. Since $u' \in \mathfrak{h}$ by the previous argument, also $u'' \in \mathfrak{h}$. In each of the cases above, one of the eigenspaces of $\alpha$, call it $E$, is $\uu(1)$, $\su(2)$ or $\uu(2)$. Since $u'' \in \mm$, by \eqref{Brackets} the transformation $\ad_{u''}$ maps $E \subset \uu(2)$ into $\mm$. At the same time, $\ad_{u''}$ commutes with $\alpha$ by assumption, so it must also preserve its eigenspace $E$. Since $E \cap \mm = 0$, it follows that $\ad_{u''}$ vanishes on $E$. If $v_8 \in E$, this forces $u'' = 0$, because $\ad_{v_8}$ has zero kernel on $\mm$. 
If $\su(2) \subset E$, it also forces $u'' = 0$, since $\ad_{\su(2)}$ also acts on $\mm \simeq \CC^2$ with zero kernel. Hence $u = u'$ and $\mathfrak{h} = \uu(2)$, so after exponentiating we get $H_0 = \U(2)$ for the connected group components. Thus, $\Iso_0(g)$ is the image of $\SU(3) \times \U(2)$ as a transformation group of $K$.

Finally, the kernel of the action of $\SU(3) \times \U(2)$ consists of the pairs $(h_1, h_2)$ with $h_1 k h_2^{-1} = k$ for all $k$, i.e.\ $h_1 = h_2$ in the centre $\ZZ_3$ of $\SU(3)$, which is contained in $\U(2)$. The isomorphism with $(\SU(3) \times \SU(2) \times \U(1))/\ZZ_6$ follows from $\U(2) \simeq (\SU(2) \times \U(1))/\ZZ_2$, as described in \cite{Bap1}.
\end{proof}

\section{Proofs for section \ref{SectionFluxForms}}
\label{AppendixFluxForms}

\subsection{Closed $\U(2)$-invariant forms}
\label{AppendixClosedForms}

\begin{lemma}
\label{LemmaInvariant2Forms}
The left-invariant 2-forms on $K$ that are invariant under $\U(2)$-right translations are the multiples of $\dd \theta^8$.
\end{lemma}
\begin{proof}
Identifying the space of left-invariant 2-forms with $\Lambda^2 \su(3)^\ast$, and identifying $\su(3)^\ast \simeq \su(3)$ through the invariant inner product, we need elements of $\Lambda^2 \su(3)$ that are invariant under the $\Ad_{\U(2)}$-action. By decomposition \eqref{Splitting},
\[
\Lambda^2 \su(3) \; = \; \Lambda^2 \su(2) \, \oplus \, \big(\uu(1) \otimes \su(2)\big) \, \oplus \, \big(\uu(1) \otimes \mm\big) \, \oplus \, \big(\su(2) \otimes \mm\big) \, \oplus \, \Lambda^2 \mm \ .
\]
An invariant element of $V \otimes W$, for orthogonal representations $V$ and $W$, is the same as an equivariant linear map $V \rightarrow W$. By Schur's lemma, it vanishes when $V$ and $W$ are irreducible and inequivalent. This rules out the second, third and fourth summands. 

The bracket $u \wedge v \mapsto [u, v]$ is an equivariant linear map $\Lambda^2 \su(2) \rightarrow \su(2)$, because each $\Ad_h$ is a Lie algebra automorphism, $\Ad_h [u, v] = [\Ad_h u, \Ad_h v]$. It is an isomorphism, because it maps the basis $v_2 \wedge v_3$, $v_3 \wedge v_1$, $v_1 \wedge v_2$ to $- \frac{1}{a} v_1$, $- \frac{1}{a} v_2$, $- \frac{1}{a} v_3$. 
But $\su(2)$ has no non-zero $\Ad_{\U(2)}$-invariant vectors, so $\Lambda^2 \su(2)$ contains no invariants either.

It remains to consider $\Lambda^2 \mm$. A 2-form $\omega$ on $\mm$ is equivalent to a $\langle , \rangle$-antisymmetric, $\mathbb{R}$-linear operator $J_\omega$ defined by $\omega(X, Y) = \langle J_\omega X, Y \rangle$. Then $\omega$ is $\U(2)$-invariant iff $J_\omega$ commutes with the $\U(2)$-action on $\mm$, since this action is $\langle , \rangle$-orthogonal. Every $\RRR$-linear operator on $\mm$, such as $J_\omega$, is the sum of a complex-linear and a conjugate-linear one. The two parts are $\frac{1}{2}(J - IJI)$ and $\frac{1}{2}(J + IJI)$, with $I$ the multiplication by $i$ on $\mm \simeq \CC^2$. Both parts commute with $\U(2)$ if the operator $J_\omega$ does, since $\U(2)$ acts complex-linearly and commutes with $I$. At the same time, by \eqref{MElements}, $\mm$ is an irreducible complex representation of $\U(2)$ that is not isomorphic to its complex conjugate. By Schur's lemma, the complex-linear operators on $\mm$ that commute with $\U(2)$ are the complex multiples of the identity. Moreover, there are no non-zero $\U(2)$-commuting conjugate-linear operators on $\mm$, as those would define an isomorphism to the conjugate representation. We conclude that $J_\omega$ must be purely complex-linear and act on $\mm $ as $\alpha + \beta I$, with $\alpha, \beta \in \RRR$. 

Multiplication by $\alpha$ is $\langle , \rangle$-symmetric, while $I$ is $\langle , \rangle$-antisymmetric, since \eqref{InnerProduct} and \eqref{MElements} say that $\langle X_\phi, X_\psi \rangle = 4 a^2\, \mathrm{Re}(\phi^\dag \psi)$. Since $J_\omega$ is $\langle , \rangle$-antisymmetric, we must have $\alpha = 0$ and $J_\omega = \beta I$. The conclusion is that all $\U(2)$-invariant 2-forms on $\mm$ belong to a one-dimensional space. We need a generator for that space. The 1-form $\theta^8$ is $\Ad_{\U(2)}$-invariant, because the dual vector $v_8$ spans the centre of $\uu(2)$. Since $\dd$ commutes with pull-backs of forms by right translations, also $\dd \theta^8$ is $\U(2)$-invariant. Since \eqref{MaurerCartan} yields $\dd \theta^8 = \frac{1}{a} (f_{458}\, \theta^{45} + f_{678}\, \theta^{67}) = \frac{\sqrt{3}}{2a}\, (\theta^{45} + \theta^{67}) \neq 0$, we conclude that it indeed spans the space of left-invariant and $\U(2)$-right-invariant 2-forms on $K$.
\end{proof}

\vspace{.1cm}

\begin{proof}[\bf Proof of proposition \ref{PropH0}]
Let $\omega$ be a closed, left-invariant and $\Ad_{\U(2)}$-invariant 3-form. Since $H^3(K; \RRR)$ is spanned by $[H_0]$, its class is a multiple $c\, [H_0]$, so $\omega - c H_0 = \dd \beta$ for some 2-form $\beta$. The form $\omega - c H_0$ is invariant under the action of $\SU(3) \times \U(2)$ on $K$ and $\dd$ commutes with pull-backs. So, replacing $\beta$ by its average over this compact group, if necessary, we can choose $\beta$ to be a $\SU(3) \times \U(2)$-invariant 2-form. Thus, from lemma \ref{LemmaInvariant2Forms}, $\beta$ is a multiple of $\dd \theta^8$. Hence $\dd\beta = 0$ and $\omega = c H_0$. The three components $H^{(s)}$ are invariant and linearly independent of $H_0$, so they are not closed.

For the last assertion, let $g$ be a $\GSM$-invariant metric. From lemma \ref{LemmaIsometryGroup}, or directly by lemma \ref{LemmaU2Metrics}, its isometry group contains the left translations and the right translations by $\U(2)$. An isometry in the identity component of the isometry group acts trivially on cohomology and commutes with the Hodge operator. So it preserves the harmonic representative of each cohomology class. Hence the harmonic representative of $[H_0]$ is a closed, $\SU(3) \times \U(2)$-invariant 3-form. By the first assertion, it is a multiple of $H_0$, and since it lies in the class $[H_0]$, it equals $H_0$.
\end{proof}

\vspace{.1cm}

\begin{proof}[\bf Proof of lemma \ref{LemmaHarmonicFive}]
The Hodge operator commutes with the Hodge Laplacian, so $\star_g h_g$ is harmonic. It is non-zero because $h_g$ is non-zero. Since $H^5(K; \RRR)$ is one-dimensional, the space of harmonic 5-forms is one-dimensional, hence it is spanned by $\star_g h_g$. By Poincaré duality, a class in $H^5(K; \RRR)$ is determined by its pairing with $[H_0]$. Since $H_0 - h_g$ is exact and $\star_g h_g$ is closed, Stokes' theorem gives 
\[
\int_K H_0 \wedge \star_g h_g \; =\; \int_K h_g \wedge \star_g h_g  \; = \; \| h_g \|^2 \ .
\]
On the other hand, $\int_K H_0 \wedge c \star_0 H_0 = c\, \| H_0 \|_0^2$, by \eqref{PairingH0}. So the multiple $b \star_g h_g$ represents $c\, [\star_0 H_0]$ when $b\, \| h_g \|^2 = c\, \| H_0 \|_0^2$.
\end{proof}

\vspace{.1cm}

\begin{proof}[\bf Proof of lemma \ref{LemmaHarmonicProjection}]
The harmonic representative has the form $h_g = H_0 + \dd\beta$ and satisfies $\dd  h_g = \dd^\ast h_g = 0$, by definition. Since left translations are isometries that commute with the Hodge operator, $\dd$ and $\dd^\ast$, if the harmonic representative weren't left-invariant, it could be averaged to be so. So by the uniqueness of the harmonic representative, it must actually be left-invariant. Since $H_0$ is left-invariant, this means that also $\dd \beta$ is, and hence $\beta$ can be chosen to be left-invariant, after averaging if necessary. 
Since both $\beta$ and $h_g$ are left-invariant, the functions $\langle \dd\beta, h_g \rangle_g$ and $\langle \beta, \dd^\ast h_g \rangle_g$ are constant on $K$, and their integrals coincide by definition of $\dd^\ast$. Hence $\langle \dd \beta, h_g \rangle_g = \langle \beta, \dd^\ast h_g \rangle_g$ pointwise, i.e.\ on left-invariant forms $\dd^\ast$ is the pointwise adjoint of $\dd$. Since $\dd^\ast h_g$ is itself a left-invariant 2-form, it vanishes if and only if $h_g$ is pointwise $g$-orthogonal to the space $\dd \Omega^2_L$. But $h_g = H_0 + \dd\beta$  is in the affine space $H_0 + \dd \Omega^2_L$, so it must be of the form  $H_0 - \pi_g(H_0)$. This is also the element of smallest norm.
\end{proof}

\section{Proofs for section \ref{SectionU2Vacua}}
\label{AppendixProofsU2}

\subsection{Proofs for section \ref{SectionBlockEquations}}
\label{AppendixProofsSectionBlockEquations}

\begin{proof}[\bf Proof of lemma \ref{LemmaHHBlocks}]
By \eqref{PropertiesCircProduct}, $(\omega \circ \omega)(V, V) = |\iota_V \omega|^2$. Let $\omega$ be a 3-form whose monomials in the coframe dual to $\{V_a\}$ have exactly $p_B$ legs in a block $B$. Then $\sum_{V_a \in B} |\iota_{V_a} \omega|^2 = p_B\, |\omega|^2$, since each monomial is counted once for each of its legs in $B$. 
The three components $H^{(s)}$ of \eqref{H0Components} have $(p_{\uu(1)}, p_{\su(2)}, p_\mm) = (0, 3, 0)$, $(0, 1, 2)$ and $(1, 0, 2)$. Their contractions with a vector of a fixed block are mutually orthogonal, since these contractions have legs in different blocks. Denote by $b_s := a^2 |H^{(s)}|^2_g$ the three terms of \eqref{NormH0U2}. Then the sums of $a^2 |\iota_{V_a} H_0|^2$ over all the vectors $V_a$ in a block are: $b_3$ for the block $\uu(1)$, $3 b_1 + b_2$ for the block $\su(2)$, and $2 b_2 + 2 b_3$ for $\mm$. By $\U(2)$-invariance the value is the same for all vectors $V_a$ of a block, so dividing by the dimensions $1$, $3$ and $4$ gives $b_3$, $b_1 + \frac{1}{3} b_2$ and $\frac{1}{2} (b_2 + b_3)$, which are the values \eqref{HHBlocks}.
\end{proof}

\vspace{.1cm}

\begin{proof}[\bf Proof of proposition \ref{PropBlockEquations}]
The fluxes are harmonic, by proposition \ref{PropH0} and because $\star_g$ commutes with the Hodge Laplacian. Their norms $|H_K| = |H_0|_g$ and $|G_K| = r\, |H_0|_g$ are constant on $K$, because the forms and the metric are left-invariant. So theorem \ref{TheorVacuumEquations} applies. Its equation \eqref{FourDEquation} gives $\Ric_{g_M} = \lambda_M\, g_M$ with $\lambda_M = \frac{1}{10} \big( 2 \Lambda - |H_0|^2_g - 2 r^2 |H_0|^2_g \big)$, and then
\[
\lambda_K \; = \; \lambda_M \: + \: \tfrac{1}{2}\,  |G_K|^2  \; = \; \lambda_M \: + \: \tfrac{1}{2}\, r^2 |H_0|^2_g \; = \; \tfrac{1}{10} \big( 2 \Lambda - (1 - 3 r^2)\, |H_0|^2_g \big) \ ,
\]
which is \eqref{LambdaBlock}. By the discussion before lemma \ref{LemmaHHBlocks}, the internal equation \eqref{TorsionEinstein} is equivalent to its values on the three vectors $V_8$, $V_1$ and $V_4$. By \eqref{RicciU2}, the values of $a^2 \Ric_g$ on these vectors are
\[
\frac{3\, \ell_1^2}{4\, \ell_3^4} \ , \qquad \qquad \frac{1}{2\, \ell_2^2} + \frac{\ell_2^2}{4\, \ell_3^4} \ , \qquad \qquad \frac{3}{2\, \ell_3^2} - \frac{3\, (\ell_1^2 + \ell_2^2)}{8\, \ell_3^4} \ .
\]
Subtracting $\frac{1}{2} (1 - r^2)$ times the values \eqref{HHBlocks}, as prescribed by the internal equation \eqref{TorsionEinstein}, we obtain the left-hand sides of \eqref{BlockU1}--\eqref{BlockM}.
\end{proof}

\subsection{Proof of theorem \ref{TheoSolutions}}
\label{AppendixProofTheorem}

The proof is a direct analysis of the three block equations \eqref{BlockU1}--\eqref{BlockM} of proposition \ref{PropBlockEquations}. Their two differences involve neither $\Lambda$ nor $\lambda_K$. The lemma below shows that they are linear in the quantity $s = (1 - r^2)/\ell_2^4$, and that eliminating $s$ gives the equation $P(x, y) = 0$.

We will also need the function $\sigma(x, y)$ in \eqref{DefinitionSigma}, whose denominator is $1 - x^2$. On the line $x = 1$, a direct substitution in definition \eqref{AlgebraicCurveEquation} yields
\beq
\label{PLineXOne}
P(1, y) \; = \; - 4\, (y^2 - 1)^2 (y^2 + 1) \ ,
\eeq
which vanishes for $y > 0$ only at $y = 1$. So $(1, 1)$ is the only point of the curve $\Gamma$ in \eqref{DefinitionAlgebraicCurve} with $x = 1$. The function $\sigma(x, y)$ is well defined at all the other points of the curve.

\begin{lemma}
\label{LemmaShapeEquations}
Let $x$, $y$ and $\ell_2$ be positive and let $s$ be real. Write $\ell_1 = x \ell_2$, $\ell_3 = y \ell_2$ and $1 - r^2 = s\, \ell_2^4$ in the left-hand sides of \eqref{BlockU1}--\eqref{BlockM}. Then:
\begin{itemize}
\item[(i)] the left-hand side of \eqref{BlockSU2} equals $(1 - s)\, (2y^4 + 1) / (4 y^4 \ell_2^2)$;
\item[(ii)] the three left-hand sides of \eqref{BlockU1}--\eqref{BlockM} coincide if and only if
\begin{align}
\label{ShapeLinearEquations}
s\, \big( 2 x^2 y^4 + x^2 - 3 \big) \; &= \; x^2 \big( 2 y^4 - 3x^2 + 1 \big) \  \linebr
s\, (1 - x^2) \; &= \; x^2 \big( 3x^2 - 4y^2 + 1 \big) \ ; \nonumber
\end{align}
\item[(iii)] if $(x, y) \neq (1, 1)$, the two equations \eqref{ShapeLinearEquations} hold iff $P(x, y) = 0$ and $s = \sigma(x, y)$.
\end{itemize}
\end{lemma}
\begin{proof}
Denote by $B_1$, $B_2$ and $B_3$ the three left-hand sides. After the substitutions, 
\begin{align}
B_1 \;&= \; \frac{3 x^2}{4 y^4 \ell_2^2} - \frac{3 s}{4 x^2 y^4 \ell_2^2}  \qquad \qquad  B_2 \; = \; \frac{1}{\ell_2^2} \Big( \frac{1}{2} + \frac{1}{4 y^4} \Big) \: - \: \frac{s}{\ell_2^2} \Big( \frac{1}{2} + \frac{1}{4 y^4} \Big)  \nonumber  \linebr
B_3 \; &= \; \frac{3}{2 y^2 \ell_2^2} \: - \: \frac{3 (x^2 + 1)}{8 y^4 \ell_2^2} \: - \: \frac{3 s\, (x^2 + 1)}{8 x^2 y^4 \ell_2^2} \ .  \nonumber
\end{align}
The expression for $B_2$ is (i). Multiplying by $8\, x^2 y^4 \ell_2^2$ and taking the differences, we get 
\begin{align*}
4 x^2 y^4 \ell_2^2\, (B_1 - B_2) \; &= \; s\, \big( 2 x^2 y^4 + x^2 - 3 \big) \: - \: x^2 \big( 2 y^4 - 3x^2 + 1 \big) \  \linebr
8 x^2 y^4 \ell_2^2\, (B_1 - B_3) \; &= \; 3 \, \big[ \, x^2 \big( 3x^2 - 4y^2 + 1 \big) \: - \: s\, (1 - x^2) \, \big] \ .
\end{align*}
So the three left-hand sides  \eqref{BlockU1}--\eqref{BlockM} are equal if and only if both right-hand sides vanish, which is (ii).

For (iii), we first show that, when $(x, y) \neq (1, 1)$, each of the two conditions in (iii) implies $x \neq 1$. On the one hand, for $x = 1$ the second equation in \eqref{ShapeLinearEquations} reads $0 = 4 - 4 y^2$, which forces $y = 1$. On the other hand, for $x = 1$ the equation $P(x, y) = 0$ also forces $y = 1$, by \eqref{PLineXOne}. So we must have $x \neq 1$ in both cases. Now, for $x \neq 1$, the second equation in \eqref{ShapeLinearEquations} is equivalent to $s = \sigma(x, y)$. Substituting this value of $s$ in the first equation and multiplying by $1 - x^2$, a direct expansion gives the identity
\[
0 \; = \; (1 - x^2) \Big[ \sigma(x, y)\, \big( 2 x^2 y^4 + x^2 - 3 \big) \: - \: x^2 \big( 2 y^4 - 3x^2 + 1 \big) \Big] \; = \; 2 x^2\, P(x, y) \ .
\]
Since $x > 0$ and $x \neq 1$, the first equation  in \eqref{ShapeLinearEquations} then holds iff $P(x, y) = 0$.
\end{proof}

\vspace{.1cm}

\begin{proof}[\bf Proof of theorem \ref{TheoSolutions}]
We first show that the configuration in the statement of the theorem is a vacuum. Let $x$, $y$ and $\ell_2$ be as in the statement. Since $P(x, y) = 0$ and $(x, y) \neq (1, 1)$, formula \eqref{PLineXOne} shows that $x \neq 1$, so $\sigma = \sigma(x, y)$ is well defined. By hypothesis in the theorem, $1 - \sigma \ell_2^4 \geq 0$, so the square root $r := \sqrt{1 - \sigma \ell_2^4}$ is a well-defined non-negative number and $\sigma = (1 - r^2)/\ell_2^4$. 
Then the fluxes \eqref{Solution3Form} and \eqref{Solution5Form} are those of proposition \ref{PropBlockEquations} with $c = \pm r$. By lemma \ref{LemmaShapeEquations} applied with $s = \sigma$, the three left-hand sides of \eqref{BlockU1}--\eqref{BlockM} are equal, and their common value is $(1 - \sigma)(2y^4 + 1)/(4 y^4 \ell_2^2)$. So the three block equations hold precisely when $\lambda_K$ satisfies the first formula in \eqref{SolutionEinsteinConstants} and $\Lambda$ is related to $\lambda_K$ by equation \eqref{LambdaBlock}. 
Solving \eqref{LambdaBlock} for $\Lambda$ and using the identities $1 - 3 r^2 = - (2 - 3 \sigma \ell_2^4)$ and \eqref{NormH0xy}, we obtain equation \eqref{SolutionLambda}. 
With this value of $\Lambda$, proposition \ref{PropBlockEquations} shows that the configuration is indeed a vacuum for any metric $g_M$ with $\Ric_{g_M} = \lambda_M\, g_M$, where $\lambda_M = \lambda_K - \frac{1}{2} r^2 |H_0|^2_g$. Using \eqref{NormH0xy} again and the previous expression for $r$, this condition for $\lambda_M$ becomes the second formula in \eqref{SolutionEinsteinConstants}. This concludes the proof that the configuration in the statement is a vacuum. 

Notice as well that, for this vacuum solution, \eqref{Solution3Form} and \eqref{Solution5Form} imply that
\[
\frac{|G_K|_g^2}{|H_K|_g^2} \; =\;  (1 - \sigma \, \ell_2^4) \: \frac{|\star_g H_0|_g^2}{|H_0|_g^2} \; =\;  1 - \sigma\, \ell_2^4 \ ,
\]
since $\star_g$ preserves pointwise norms.

Conversely, now take a product configuration $(g_M + g_K, H_K, G_K)$ that is a vacuum of section \ref{SectionReduction}, and such that $g_K$ is $\SU(3) \times \U(2)$-invariant, not bi-invariant and $H_K \neq 0$. 
We know that the Cartan 3-form $H_0$ is $g_K$-harmonic, by proposition \ref{PropH0}. Also $H_K$ is $g_K$-harmonic, by lemma \ref{LemmaHarmonicFluxes} and the equations of motion of section \ref{SectionReduction}. Since $H^3(K; \mathbb{R}) =  \mathbb{R}$, Hodge theory implies that $H_K = \eta\, H_0$ for a real constant, which satisfies $\eta \neq 0$ because $H_K \neq 0$. 
After the rescaling of lemma \ref{LemmaScaling} with $t = 1/|\eta|$, we obtain a vacuum with $H_K = \pm H_0$, and lemma \ref{LemmaHarmonicFluxes} gives $G_K = c \star_g H_0$ for a real constant $c$. 

We can write the lengths of $g_K$ as $(\ell_1, \ell_2, \ell_3) = (x \ell_2, \ell_2, y \ell_2)$, as in theorem \ref{TheoSolutions}. Then $(x, y) \neq (1, 1)$, because $g_K$ is not bi-invariant. By proposition \ref{PropBlockEquations}, the three block equations hold, and in particular their left-hand sides are equal, with $r = |c|$. By lemma \ref{LemmaShapeEquations} applied with $s := (1 - r^2)/\ell_2^4$ we get that $P(x, y) = 0$ and $s = \sigma(x, y)$. In particular $1 - \sigma \ell_2^4 = r^2 \geq 0$, which is the condition $\ell_2^{-4} \geq \sigma(x, y)$  of theorem \ref{TheoSolutions}. 
Also $c = \pm \sqrt{1 - \sigma \ell_2^4}$, and hence $G_K$ satisfies \eqref{Solution5Form}. By lemma \ref{LemmaShapeEquations}(i), the common value of the left-hand sides is $a^2 \lambda_K = (1 - \sigma)(2y^4 + 1)/(4 y^4 \ell_2^2)$, which is the first formula in \eqref{SolutionEinsteinConstants}. Moreover, proposition \ref{PropBlockEquations} tells us that \eqref{LambdaBlock} holds and that $\lambda_M = \lambda_K - \frac{1}{2} r^2 |H_0|^2_g$. Formula \eqref{NormH0xy} gives us the expression of $|H_0|^2_g$ for the metrics parameterized by $(x, y, \ell_2)$. Using identity $r^2 = 1 - \sigma \ell_2^4$, we obtain \eqref{SolutionLambda} and the second formula in \eqref{SolutionEinsteinConstants}. Thus, our rescaled vacuum is one of the configurations of theorem \ref{TheoSolutions}.
\end{proof}

\vspace{.1cm}

Finally, we derive the formulas of remark \ref{RemarkSolutions} for the bi-invariant case, which also follow from proposition \ref{PropBlockEquations}. For $\ell_1 = \ell_2 = \ell_3 = \ell$, the three equations \eqref{BlockU1}--\eqref{BlockM} reduce to
\[
a^2 \lambda_K \; = \; \frac{3}{4\, \ell^2} \: - \: \frac{3\, (1 - r^2)}{4\, \ell^6} \ ,
\]
which is the first equation in \eqref{BiInvariantConstants}. Moreover, we have that $a^2 |H_0|^2_g = 4/\ell^6$ by \eqref{NormH0U2}, and that $\star_g H_0 = \ell^2 \star_0 H_0$ by \eqref{StarGH0}. This produces the 5-form $G_K = \pm\, r\, \ell^2 \star_0 H_0$ in remark \ref{RemarkSolutions}. Then the conditions \eqref{LambdaBlock} and $\lambda_M = \lambda_K - \frac{1}{2} r^2 |H_0|^2_g$ of proposition \ref{PropBlockEquations} give the values of $\Lambda$ and $\lambda_M$ in \eqref{BiInvariantConstants}. Note that no condition is imposed on the constant $r = |c|$ of proposition \ref{PropBlockEquations}, which becomes a free parameter of the bi-invariant vacuum solutions.

\subsection{Proofs for section \ref{SectionAlgebraicCurve}}
\label{AppendixProofsSectionAlgebraicCurve}

\begin{proof}[\bf Proof of lemma \ref{LemmaRootBranches}]
The sum of the two roots is positive, since
\[
2y^6 - y^4 + y^2 + 1 \; = \;   2\, y^2\, \big(y^2 - \tfrac{1}{4}\big)^2 + \tfrac{7}{8}\, y^2  \: + \: 1 \ .
\] 
Their product is $-(y^4 - 6y^2 + 2)/(3y^4)$, which is positive exactly for $3 - \sqrt{7} < y^2 < 3 + \sqrt{7}$. So both roots are positive in this interval. Outside it only the larger one is positive, which is $X_+$ for $y > 1$ and $X_-$ for $0< y < 1$. 
\end{proof}

\vspace{.1cm}

\begin{proof}[\bf Proof of lemma \ref{LemmaSigmaRootBranches}]
 First, $\sigma$ does not vanish on $\Gamma$ away from the node. Indeed, if $\sigma = 0$, definition \eqref{DefinitionSigma} implies that $3x^2 = 4y^2 - 1$. Substituting this relation into the equation $3 \, P(x, y) = 0$, it reduces to $(y^2 - 1)^3 = 0$, so we must have $x = y = 1$, which is the node. 
 Second, $\sigma(x, y)$ is finite on $\Gamma$ away from the node, because $x \neq 1$ there. Indeed, the equation $P(1, y) = 0$ only has one positive solution with $y=1$,  which is again the node. So $\sigma$ has a constant sign on each of the four arcs into which the node divides $\Gamma$. Which sign is that can be confirmed by substituting four explicit values of $y^2$ and $x^2 = X_\pm (y)$ into expression \eqref{DefinitionSigma} for $\sigma$. Finally, by theorem \ref{TheoSolutions}, $|G_K|^2/|H_K|^2 = 1 - \sigma \ell_2^4$, which is smaller than $1$ iff $\sigma > 0$.
\end{proof}

\vspace{.1cm}

\begin{proof}[\bf Proof of lemma \ref{LemmaRelativeInternalLengths}]
Since $P$ is quadratic in $X = x^2$ with positive leading coefficient, $P < 0$ exactly between its two roots. A direct substitution in \eqref{AlgebraicCurveEquation} gives $P(y, y) = -(y^2 - 1)^2 (y^4 + 2)$, which is negative for $y \neq 1$. So $X = y^2$ lies strictly between the two roots, i.e.\ $X_-(y) < y^2 < X_+(y)$. On $\Gamma_+^{\,y > 1}$ this implies that $x > y > 1$. The length inequalities for the associated vacuum solutions follow directly from \eqref{SolutionLengths}.

The inequality $\sigma > 0$ on this half-branch was proved in lemma \ref{LemmaSigmaRootBranches}. For the upper bound, a direct expansion of \eqref{DefinitionSigma} and \eqref{AlgebraicCurveEquation} gives the identity
\[
(x^2 - 1) \Big[ \big( 1 - \sigma(x, y) \big) \big( 3\, (x^2 - 1) + 2x^2 (y^4 - 1) \big) \: - \: 3\, (x^4 - 1) \Big] \; = \; 2x^2 \, P(x, y) \ .
\]
Thus, at the points of $\Gamma$ with $x \neq 1$, we have
\beq
\label{OneMinusSigma}
1 - \sigma \; = \; \frac{3\, (x^4 - 1)}{3\, (x^2 - 1) \: + \: 2x^2 (y^4 - 1)} \ .
\eeq
On the half-branch we have $x > 1$ and $y > 1$, so the numerator and the denominator are both positive, and hence $\sigma < 1$.
\end{proof}

\subsection{Proofs for section \ref{SectionSlices}}
\label{AppendixProofsSectionSlices}

\begin{proof}[\bf Proof of corollary \ref{CorMinkowskiSlices1}]
By theorem \ref{TheorVacuumEquations}, we have that for product vacua $\lambda_M = \frac{1}{10} \big( 2 \Lambda - |H_K|^2 - 2 |G_K|^2 \big)$ and $\lambda_K = \lambda_M + \frac{1}{2} |G_K|^2$. So a short algebraic manipulation shows that $\lambda_M = 0$ if and only if $\lambda_K = \frac{1}{2} |G_K|^2$, and $\Lambda = 0$ if and only if $10\, \lambda_K = 3 |G_K|^2 - |H_K|^2$. These two equivalences hold for every product vacuum of \eqref{Action}.

For the $\GSM$-vacua of theorem \ref{TheoSolutions}, after eliminating $\lambda_K$ from the two equations in \eqref{SolutionEinsteinConstants}, the condition $\lambda_M = 0$ becomes 
\[
 x^2 (2y^4 + 1)(1 - \sigma)\, \ell_2^4 \; = \;  ( 1 - \sigma \ell_2^4 ) \, ( 2x^2 y^4 + 3x^2 + 3 ) \ ,
\]
which leads to the desired \eqref{MinkowskiCondition}. Similarly, after eliminating $\lambda_K$ between \eqref{SolutionLambda}  and the first equation in \eqref{SolutionEinsteinConstants}, 
the condition $\Lambda = 0$ becomes
\[
5\, x^2 (2y^4 + 1)(1 - \sigma)\, \ell_2^4 \; = \;  ( 2 - 3 \sigma \ell_2^4 ) \, ( 2x^2 y^4 + 3x^2 + 3 ) \ .
\]
which leads to the desired \eqref{LambdaZeroCondition}.
\end{proof}

\vspace{.1cm}

\begin{proof}[\bf Proof of proposition \ref{PropMinkowskiSlices2}]
Both equations \eqref{MinkowskiCondition} and \eqref{LambdaZeroCondition} have the form $\ell_2^4\, D = E$, with $E > 0$ and with $D$ the coefficient in square brackets. So they have a positive solution $\ell_2$ if and only if $D > 0$, and then the solution $\ell_2^4 = E / D$ is unique. This shows the uniqueness part. 
This solution for $\ell_2$ gives a vacuum of theorem \ref{TheoSolutions} only if it satisfies the condition $\ell_2^{-4} \geq \sigma$ of the theorem. We show that this is no obstacle, and in fact the stronger relation $\sigma \, \ell_2^4 < 1$ always holds for solutions \eqref{MinkowskiCondition} or \eqref{LambdaZeroCondition}. Indeed, if $\sigma \leq 0$, this is automatic. If $\sigma > 0$, then $(x, y)$ lies on the half-branch $\Gamma_+^{\,y > 1}$, from lemma \ref{LemmaSigmaRootBranches}, and therefore $0 < \sigma < 1$, by lemma \ref{LemmaRelativeInternalLengths}. In this case, denoting $f(x, y) := 2x^2 y^4 + 3x^2 + 3 > 0$, the Minkowski solution of \eqref{MinkowskiCondition} satisfies
\[
f  \;  = \;  \ell_2^4 \, \big[ \, x^2 (2 y^4 + 1)(1 - \sigma) \: + \: \sigma \, f  \big]  \;  > \;  \ell_2^4 \,  \sigma \, f \ ,
\]
which implies that  $ 1 > \ell_2^4 \, \sigma$. Similarly, the $\Lambda = 0$ solution of \eqref{LambdaZeroCondition} satisfies 
\[
2\, f  \;  = \;  \ell_2^4 \, \big[ \, 5\, x^2 (2 y^4 + 1)(1 - \sigma) \: + \: 3\, \sigma \, f  \big]  \;  > \;  3\, \ell_2^4 \,  \sigma \, f \ ,
\]
which implies that  $ \frac{2}{3} > \ell_2^4 \, \sigma$. Thus, we conclude that the existence of the desired vacuum solution is equivalent to the positivity $D > 0$ of the coefficient of $\ell_2^4$ in the respective equation. Moreover, we have also shown that when the solution exists it has $\sigma \, \ell_2^4 < 1$, and therefore a non-vanishing flux $G_K$, by \eqref{Solution5Form}. Also, by remark \ref{RemarkSign}, every vacuum with $\Lambda = 0$ is anti-de Sitter, and a Minkowski vacuum has $\Lambda = \frac{1}{2} |H_K|^2 + |G_K|^2 > 0$.

Finally, for $(x, y)$ in the half-branch $\Gamma_+^{\,y > 1}$ we have $0 < \sigma(x, y) < 1$, by lemma \ref{LemmaRelativeInternalLengths}, so the coefficient $D$ is a sum of positive terms, both for the Minkowski and for the $\Lambda=0$ equations. Hence $D$ is positive, and the two desired vacua exist. 
\end{proof}

\section{Proofs for section \ref{SectionStability}}
\label{AppendixStability}

\begin{proof}[\bf Proof of proposition \ref{PropPotential}]
For a left-invariant metric $g$ on $K$, all the functions in the bracket of \eqref{Potential} are constant on $K$. So $V(g) = \frac{\kappa_P}{2 \kappa_M^2}\, w / \Vol(K, g)$, where
\[
w(g) \; := \; 2 \Lambda \, - \, R_g \, + \, \tfrac{1}{2} |H_K|^2 \, + \, \tfrac{1}{2} |G_K|^2
\]
is a number. Let $g_t$ be a curve of left-invariant metrics with $g_0 = g$ and $\dot g = k$ at $t = 0$, where $k$ is a left-invariant symmetric 2-tensor. We need three first variations. First, by \cite[1.174]{Besse} or \cite{Kroncke},
\[
\tfrac{\dd}{\dd t} \Vol(K, g_t) \; = \; \tfrac{1}{2}\, (\tr_g k)\, \Vol(K, g) \ , \qquad \quad \tfrac{\dd}{\dd t} R_{g_t} \; = \; - \langle \Ric_g, k \rangle \: + \: \delta_g \delta_g k \: + \: \Delta_g (\tr_g k) \ ,
\]
where $\delta_g$ denotes minus the divergence of symmetric 2-tensors and of 1-forms \cite{Besse, Kroncke}, and $\Delta_g$ the Laplacian on functions. For left-invariant $g$ and $k$, the function $\tr_g k$ is constant, so $\Delta_g (\tr_g k) = 0$. Moreover, $\delta_g k$ is a left-invariant 1-form, so $\delta_g \delta_g k = - \mathrm{div}_g X$ for a left-invariant vector field $X$. By the Koszul formula, $\mathrm{div}_g X = - \tr(\ad_X)$, which vanishes because the compact group $K$ is unimodular \cite{Milnor}. Hence $\frac{\dd}{\dd t} R_{g_t} = - \langle \Ric_g, k \rangle$. 

Second, for a fixed $p$-form $\omega$, $\frac{\dd}{\dd t} |\omega|^2_{g_t} = - \langle \omega \circ \omega, k \rangle$, by the argument in the proof of lemma \ref{LemmaFieldEquations}. Third, the fluxes are not fixed: they are the $g_t$-harmonic representatives of fixed classes, so they move by left-invariant exact forms, $\dot H_K = \dd \dot\beta$ and $\dot G_K = \dd \dot\gamma$. By the proof of lemma \ref{LemmaHarmonicProjection}, on left-invariant forms $\dd^\ast$ is the pointwise adjoint of $\dd$. So $\langle H_K, \dd \dot\beta \rangle = \langle \dd^\ast H_K, \dot\beta \rangle = 0$, since by assumption we are choosing $H_K$ to be the $g$-harmonic representative of a fixed cohomolgy class, and hence $\dd^\ast H_K$ vanishes. Similarly for $G_K$. So the $g_K$-variation of the flux terms does not contribute, and we finally get
\[
\frac{\dd}{\dd t} \ \frac{w (g_t)}{\Vol(K, g_t)}  \ \, |_{t=0} \; = \; \frac{1}{\Vol(K, g)} \, \big\langle \Ric_g \, - \, \tfrac{1}{2} ( H_K \circ H_K + G_K \circ G_K ) \, - \, \tfrac{1}{2}\, w\, g \, , \; k \big\rangle \ .
\]
Here we have also used that $\tr_g k = \langle g , k \rangle$. Since the variation $k$ is arbitrary, $g$ is a critical point of $V(g)$ if and only if
\beq
\label{CriticalPointEquation}
\Ric_g \: - \: \tfrac{1}{2} ( H_K \circ H_K + G_K \circ G_K ) \; = \; \tfrac{1}{2}\, w \, g \ .
\eeq
This is \eqref{InternalEquation} with $\frac{1}{2} w$ in place of $\lambda_M$. To identify the two constants, we take the metric trace of the equation. Using that $\tr (H \circ H) = 3|H|^2$ and $\tr (G \circ G) = 5|G|^2$, the trace is 
\[
R_g - \tfrac{3}{2}\, |H_K|^2 - \tfrac{5}{2}\, |G_K|^2 \,=\, 4\, w  \qquad \iff \qquad 5\, R_g \,=\, 8 \, \Lambda + \tfrac{7}{2}\, |H_K|^2 + \tfrac{9}{2}\, |G_K|^2 \ .
\]
The trace of \eqref{InternalEquation}, with $\lambda_M$ given by \eqref{c0}, produces the same relation. With this value of $R_g$, the definition of $w$ gives 
\[
w \,=\, \tfrac{1}{5} \, \big( 2\, \Lambda - |H_K|^2 - 2\, |G_K|^2 \big) \,= \, 2\, \lambda_M \ .
\] 
Hence \eqref{CriticalPointEquation} and \eqref{InternalEquation} are equivalent, and 
\[
V(g) \:  = \: \frac{\kappa_P}{2\, \kappa_M^2} \ \frac{2\,\lambda_M}{ \Vol(K, g)}
\]
at a critical point, which is \eqref{PotentialCritical}. Finally, since the rescaling $\Omega$ is constant for our product configurations, we have $\Ric_{g_E} = \Ric_{g_M}$ and 
\[
\kappa_M \,V \; = \;  \frac{\lambda_M\, \kappa_P}{\kappa_M \, \Vol(K, g)} \; =\;  \lambda_M\, \Omega^2
\]
by \eqref{ConstantWeylRescaling} and \eqref{PotentialCritical}. So $\Ric_{g_E} = \kappa_M V g_E$ is equivalent to $\Ric_{g_M} = \lambda_M\, \Omega^2 g_E = \lambda_M\, g_M$.
\end{proof}

\section{Numerical details}
\label{AppendixNumerics}

{\bf Description by Claude Opus 5.5:}

\noindent
``The computations of section \ref{SectionStabilityResults} were done with the Python scripts provided, together with their output, as ancillary files with the arXiv version of this paper. They need only numpy and scipy and run in a few minutes. The file \texttt{README.txt} lists which script checks each statement of section \ref{SectionStabilityResults}. The scripts set $a = 1$.

The vacua are taken in closed form from theorem \ref{TheoSolutions}, so no equation is solved numerically to find them. On a general left-invariant metric $g_{jk} = g(v_j, v_k)$, the potential \eqref{UDefinition} is evaluated with the scalar curvature \eqref{ScalarCurvatureGeneral} and the harmonic 3-form $h_g = H_0 - \pi_g(H_0)$ of lemma \ref{LemmaHarmonicProjection}, where $\pi_g$ is the $g$-orthogonal projection onto the span of the exact forms $\dd(\theta^p \wedge \theta^q)$. The gradient of $U$ given by proposition \ref{PropPotential} agrees with finite differences, and vanishes at the vacua to relative accuracy $10^{-12}$.

Near a vacuum $g_0$, the metrics are written as $g = g_0^{1/2}\, e^X g_0^{1/2}$, with $X$ a symmetric $8 \times 8$ matrix, and the $36 \times 36$ Hessian of $U$ at $X = 0$ is computed by central finite differences with step $2 \times 10^{-3}$. The four directions $g_0^{-1/2}\, [\ad_u, g_0]\, g_0^{-1/2}$ with $u \in \mm$ are tangent to the orbit of $g_0$ under the right translations by $\exp(tu)$, so they are zero modes. They are projected out, and the signature is read from the remaining $32 \times 32$ block. Since the Hessian commutes with the action $X \mapsto \Ad_h^{-1} X \Ad_h$ of $h \in \U(2)$, the scripts also record its lowest eigenvalue in each of the six $\U(2)$-isotypic sectors.

As checks, the zero modes are annihilated by the numerical Hessian to relative accuracy $10^{-6}$, and halving the step changes the eigenvalues by less than $10^{-5}$ in relative terms. Moreover, at a bi-invariant Minkowski vacuum the Hessian has three distinct eigenvalues, with multiplicities $1$, $8$ and $27$, as required by the decomposition $\Sym^2 \su(3) = \mathbf{1} \oplus \mathbf{8} \oplus \mathbf{27}$ under $\Ad_{\SU(3)}$.''

\newpage


\renewcommand{\baselinestretch}{1.2}\normalsize

\phantomsection       

\addcontentsline{toc}{section}{References}

\renewcommand\doitext{doi:}

\end{document}